\documentclass[11pt]{article}

\usepackage[T1]{fontenc}
\usepackage[margin=1in]{geometry}
\usepackage{graphicx}
\usepackage{booktabs}
\usepackage{tabularx}
\usepackage{xcolor}
\usepackage[numbers]{natbib}
\usepackage[hidelinks]{hyperref}
\usepackage{authblk}
\usepackage[normalem]{ulem}

\newcommand{\mpasref}{\texttt{mpas\_ref}}
\newcommand{\mpasthirty}{\texttt{mpas\_30min}}
\newcommand{\aifsA}{\texttt{aifs\_13}}
\newcommand{\aifsB}{\texttt{aifs\_137}}
\newcommand{\ngcm}{\texttt{NGCM}}
\newcommand{\ombs}{O$-$F}

\title{Observation-space verification of AI weather models in JEDI}
\author[1,2]{Clémentine Hardy Gas}
\author[1,2]{Yannick Trémolet}
\author[1,2]{François Hébert}
\author[1,2]{Liam Adams}
\author[1,2]{Fábio Diniz\thanks{Current affiliation: General Electric Aerospace (GE Aerospace), Evendale, Ohio, USA}}
\author[1,2]{Steven Vahl}
\author[1,2]{Thomas Auligné}
\author[3]{Dale M. Barker}

\affil[1]{Joint Center for Satellite Data Assimilation (JCSDA), Boulder, Colorado, USA}
\affil[2]{University Corporation for Atmospheric Research (UCAR), Boulder, Colorado, USA}
\affil[3]{Centre for Climate Research Singapore, Meteorological Service Singapore, Singapore}
\date{\today}

\begin{document}
\maketitle

\begin{center}
\small
\texttt{cgas@ucar.edu}\\
\texttt{tremolet@ucar.edu}\\
\texttt{hebert@ucar.edu}\\
\texttt{adamsl@ucar.edu}\\
\texttt{fabiolrdiniz@gmail.com}\\
\texttt{vahl@ucar.edu}\\
\texttt{auligne@ucar.edu}\\
\texttt{dale\_barker@nea.gov.sg}\\
\end{center}

% ============================================================================
\begin{abstract}
Machine-learning weather models now forecast the atmosphere about as well as
conventional physics-based models when both are compared with gridded
reanalyses. Using them in data assimilation, where forecasts are combined with
observations to estimate the state of the atmosphere, requires a stricter
test: their forecasts must reproduce what real instruments measure when
converted into the observed quantities by the same software that the
assimilation system uses. We add to the Joint Effort for Data assimilation
Integration (JEDI) a generic interface through which a forecast model is run
while JEDI computes the simulated observations along the forecast. We use it to
compare two versions of the European Centre for Medium-Range Weather Forecasts
Artificial Intelligence Forecasting System (AIFS), with 13 pressure levels and
137 model levels, and the hybrid NeuralGCM model with a physics-based model,
the Model for Prediction Across Scales (MPAS). Observation-minus-forecast
(\ombs{}) departures for radiosondes, aircraft, satellite winds and satellite
radiances are computed over daily 30-hour forecasts in July 2026, without
assimilating any observations.

For cloud-free scenes over the ocean and below the stratosphere, the
machine-learning forecasts are as close to or closer to the observations than
the physics-based reference for most observation types, and this is not
explained by a loss of forecast variability. Elsewhere, the differences come
mainly from how the model state is presented to the observation calculations:
the number of vertical levels, the height of the model top, how often forecast
states are provided, and quantities the models do not predict, cloud in
particular. The 137-level AIFS meets our screening criteria for most
observation types. The results show which observations each model can already
support in data assimilation and which require further development.
\end{abstract}

\noindent\textbf{Keywords:} data assimilation; machine-learning weather models; JEDI;
observation-space verification; observation operators;

% ============================================================================
\section{Introduction}
\label{sec:intro}

Machine-learning weather models trained on reanalysis data, including
GraphCast \citep{lam2023}, Pangu-Weather \citep{bi2023}, FourCastNet \citep{pathak2022}
and AIFS \citep{aifs}, now achieve medium-range
deterministic forecast skill comparable to, and in some cases exceeding, that of
physics-based systems on commonly used WeatherBench-style metrics
\citep{wb2}. Hybrid approaches such as NeuralGCM
\citep{NGCM}, which combine a dynamical core with learned physics, extend this
class of models to longer time scales, and operational centers are beginning to
run machine-learning forecast models alongside conventional numerical prediction systems
\citep{benbouallegue2024}, or to combine the two by nudging the large scales of a
physics-based forecast toward a machine-learning one \citep{polichtchouk2026ens,polichtchouk2026}.

Despite this progress, machine-learning forecast models remain closely connected to
conventional data assimilation: they are generally initialized from analyses or
reanalyses produced by physics-based assimilation systems. An important next
step is therefore to use machine-learning forecasts within data assimilation, either as
sources of background states or as the forecast component of the assimilation
system \citep{bonavita2024}, and ultimately to train directly against
observations \citep{alexe2024,allen2025}. Existing demonstrations of machine-learning models
in variational and ensemble data assimilation
\citep[e.g.][]{xiao2023,adrian2025,slivinski2025} have often relied on
reanalysis fields or observations of variables represented directly by the
model. Using machine-learning forecasts in data assimilation with
the broader range of observations available to conventional assimilation
systems requires an additional test: whether the model state can be mapped
reliably into observation space through the observation operators used by the
assimilation system. This is a prerequisite for assimilating those observations
as well as a further measure of forecast quality.

This requirement is particularly important for four-dimensional data
assimilation. In 4D-Var, 4DEnVar and related methods, observations are compared
with the model trajectory throughout an assimilation window, so they need to be
evaluated at their actual observation times rather than only at a fixed
analysis time. A model intended to serve as the forecast component of such a system
must produce a trajectory from which the relevant observations can be evaluated
throughout the assimilation window, including the effects of
vertical representation, temporal interpolation, and variables required by the
observation operators.

Observation-space evaluation provides a direct pre-assimilation
test of this requirement.
Unlike verification against a reanalysis field, it evaluates the model through
the same transformation from model state to observation space that is used in
data assimilation. It can therefore determine whether a particular observation
type can be supported by the model state and observation-processing chain
before attempting data assimilation.
This exposes several aspects of the model-to-observation
pathway that may not be apparent in model-space verification. Radiative
transfer operators, for example, are sensitive to the vertical structure and
upper boundary of the atmospheric state. Operators may also require variables
such as cloud condensate, geopotential, or surface properties that are not
explicitly carried by a machine-learning model. Finally, observations occur at irregular
times, so the temporal sampling of the model trajectory can contribute directly
to observation-minus-forecast (\ombs{}) departures, defined as
the difference between the observation ($y$) and the model-equivalent
observation (or $H(x)$) obtained by applying the observation operator to the model state.

The purpose of this study is to determine whether machine-learning
forecast states can support the assimilation of observations within an existing
data-assimilation observation-processing framework. Rather than introducing a
new observation-space diagnostic, we use the observation-processing chain of an
established assimilation system to perform a pre-assimilation evaluation of
the model states and to identify observation types that can be supported
without further model or interface development.

The study has three objectives. First, we describe a model-agnostic integration
pattern in JEDI in which a forecast model supplies a state-advance method while
JEDI controls the trajectory and the observation-space calculation, and we
validate this interface against stand-alone model integrations for two machine-learning model families (Section~\ref{sec:system}). Second, we evaluate three machine-learning
configurations in observation space and examine differences in terms of
forecast activity, vertical representation, model top, temporal sampling, and
variables not explicitly carried by the model (Section~\ref{sec:results}).
Third, we use these results as a pre-assimilation screening to identify
which observation types can be supported
by each model configuration under the conditions tested here, and
which require additional model or interface development
(Section~\ref{sec:conclusions}).
Methods and data are described in Section~\ref{sec:methods}.

The study is limited to forecast evaluation. No observations are assimilated,
and the results therefore establish whether the
tested model states can support the observation-processing requirements for
particular observations, but not whether they will perform successfully when
cycled in data assimilation. In particular, good \ombs{} statistics
do not by themselves establish that cycling the model in a data assimilation
system will improve analyses or forecasts. Questions concerning
background-error statistics, ensemble behavior, tangent-linear and adjoint
models, and the application of analysis increments remain outside the scope of
this study.

% ============================================================================
\section{A model-agnostic interface in JEDI}
\label{sec:system}

\subsection{Design}
\label{sec:design}

\begin{figure}[htbp]
  \centering
  \includegraphics[width=1\textwidth]{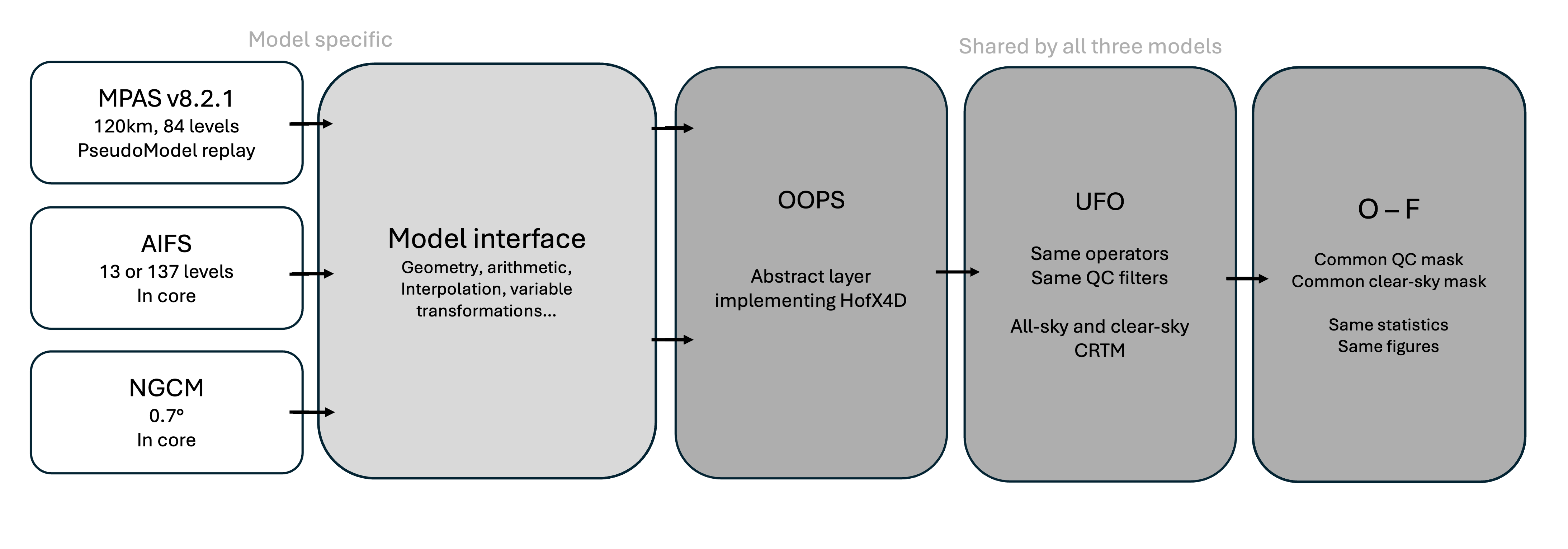}
  \caption{The verification pipeline. Left: model-specific.
    Middle: model interface. Right: from OOPS
    onward (algorithms, operators and QC in UFO, the common QC mask, the
    clear-sky mask and the statistics), are shared by all
    models.}
  \label{fig:schematic}
\end{figure}

JEDI separates the forecast model, the observation operators, and the
assimilation algorithms through common interfaces \citep{jedi,jedidesign,ufo}.
A model interface connects the forecast model to JEDI's
model-agnostic components (Fig.~\ref{fig:schematic}), allowing
JEDI to control the time loop and pass the resulting
states to the observation-space calculation. For each
observation, the model is interpolated spatially to the observation
location, and linearly in time between the two
forecast states that bracket its observation time. Because the observation-processing
components are model-independent, the same forward operators and
quality-control procedures from the Unified Forward Operator (UFO)
library \citep{ufo} can be used across all models.

In this configuration, the observation operators act as post-processors of the
forecast trajectory. They may require variables that are not explicitly
represented by a model, including cloud condensate, geopotential on model
levels or surface properties. Such quantities are derived from the available
model state using the Variable Derivation Repository (VADER; \citealp{vader}),
which provides named recipes that can be chained to construct the required
operator inputs. Table~\ref{tab:inputs} lists, for each model, what is supplied
to the operators and what is constructed; these differences are an important
part of the interpretation of the observation-space results.

\begin{table}[htbp]
  \centering
  \renewcommand{\arraystretch}{1.3}
  \caption{Inputs to the observation operators. The radiative transfer
    operator is CRTM \citep{crtm} for all models.}
  \label{tab:inputs}
  \footnotesize
  \begin{tabularx}{\textwidth}{>{\raggedright}p{2.9cm}*{4}{>{\raggedright\arraybackslash}X}}
    \toprule
    Operator input & AIFS-13 & AIFS-137 & NeuralGCM & MPAS \\
    \midrule
    $T$, $q$, $u$, $v$, surface pressure & model output & model output & model output (decoded, on $\sigma$ layers) & model output \\
    Geopotential & model output & hydrostatic reconstruction & hydrostatic reconstruction & model output \\
    Cloud liquid and ice & diagnosed from RH & diagnosed from RH & model output & model output \\
    Cloud fraction & not available per layer; defaults to 1 & not available; defaults to 1 & not available; defaults to 1 & not used; defaults to 1 \\
    Atmosphere above the model top & climatology above the 25\,hPa interface & none needed & none added; one temperature for the top layer, 0 to $\approx$\,31\,hPa & none needed (top near 70\,km) \\
    Damping near the model top & none & none & none & vertical velocity above 20\,km; horizontal wind above $\approx$\,47\,km \\
    Skin temperature & model output & model output & ERA5 initial state & model output \\
    Soil temperature and moisture & model output & ERA5 initial state & ERA5 initial state & model output \\
    Snow & ERA5 initial state & ERA5 initial state & ERA5 initial state & model output \\
    Sea ice & ERA5 initial state & ERA5 initial state & ERA5 initial state & ERA5 initial state \\
    Infrared land emissivity & CRTM default & CRTM default & CRTM default & IGBP tables \\
    \bottomrule
  \end{tabularx}
\end{table}

Two VADER treatments are particularly relevant here. For models without a
prognostic three-dimensional geopotential, geopotential on model levels is
reconstructed by integrating the hydrostatic equation upward from the surface,
an approximation that would need revisiting, or a predicted geopotential, for
nonhydrostatic convective-scale models.
For models without prognostic cloud condensate, cloud liquid water (above freezing)
or ice are diagnosed from relative humidity: condensate is placed in every layer
whose humidity exceeds a threshold that varies with height, increasing with the
excess humidity up to a fixed cap per layer. No cloud fraction is supplied, so
the operator treats the field as fully cloudy. This prescription is
intentionally simple and is not intended as a physical cloud representation.
Its purpose is to show how the treatment of a variable absent from the
model can influence the resulting departures (Section~\ref{sec:cloud}). Because
the cap applies per layer, the condensate path of a moist column increases with
the number of layers it contains.

When the uppermost interface of a model lies below the top of the CRTM
atmosphere, CRTM completes the profile with a climatological profile (the US
Standard Atmosphere) joined to the model's uppermost layer. This applies only
to AIFS-13, whose top layer is centered at 50\,hPa and bounded by an interface
at 25\,hPa, so that climatological information is used in the region that the
upper AMSU-A sounding channels are sensitive to. AIFS-137 and MPAS extend high
enough to require no extension. The NeuralGCM top interface is at zero pressure,
so no climatology is added either, but its whole top layer, from about 31\,hPa
to the top of the atmosphere, is represented by a single temperature
(Section~\ref{sec:top}).

\subsection{Models}
\label{sec:models}

The two AIFS configurations \citep{aifs} are initialized from ERA5 and advanced
in their native 6\,h step within JEDI. AIFS-13 \citep{aifssingle},
the first operational implementation,
carries an isobaric state on 13 pressure levels at N320 resolution and includes
geopotential as a prognostic variable. AIFS-137 \citep{polichtchouk2026} carries 137 model levels at
O96 resolution and does not include geopotential on its model levels; it
carries only a few single-level pressure fields (850\,hPa temperature and wind,
500\,hPa geopotential) alongside its model-level state.
Both configurations were pre-trained on ERA5 and then fine-tuned on operational
IFS analyses, so ERA5 initial conditions differ slightly from those they were
last trained on. Neither AIFS configuration predicts cloud condensate.

NeuralGCM \citep{NGCM} is a hybrid model combining a differentiable spectral
dynamical core with learned physics, and learned mappings between its internal
state and reanalysis variables. We use the deterministic 0.7$^\circ$
configuration, which advances an internal state hourly on 32 equidistant
$\sigma$ layers on a TL255 grid. The uppermost layer extends from the model top
to approximately 31\,hPa, with its center near 16\,hPa. JEDI receives the
decoded model output, including cloud liquid water and ice, on the $\sigma$ layers,
so NeuralGCM presents the operators with hourly states.

MPAS v8.2.1 \citep{mpas} is used at 120\,km horizontal resolution with 84
levels and a model top near 70\,km. Its 6-hourly states are supplied to the
same observation-processing chain as the machine-learning configurations. The same MPAS
forecast is also supplied at 30\,min intervals to isolate the effect of
temporal sampling (Section~\ref{sec:timeinterp}). The machine-learning configurations are run on a single GPU, while MPAS is run on CPUs; all models are run at double precision.

\subsection{Validation}
\label{sec:validation}

Before comparing the forecasts, we verify that the JEDI interface reproduces the
trajectories produced by the corresponding stand-alone model implementations.
For both AIFS configurations, the checkpoint was run from the same initial state both inside
JEDI and with ECMWF's \texttt{anemoi-inference} \citep{anemoi} and the
1000\,hPa temperature of the two runs was compared at every output time. The
root-mean-square difference is about a tenth of a kelvin and remains nearly constant
from the initial time to 30\,h. Because the difference is already
present at the initial time, before the model has taken a step,
it comes from how the initial state is prepared in the two workflows
rather than from the forecast. Its lack of growth over the subsequent
30\,h indicates that the forecast
steps executed within JEDI reproduce those of the stand-alone model.

For NeuralGCM, the stand-alone run uses the model's own pressure-level output,
whereas JEDI carries the decoded state on the $\sigma$ layers, interpolated
here to the same pressure levels. The two read-outs are not identical, so the
runs differ by a few tenths of a meter per second in tropospheric wind even at
the initial time. This difference grows slightly over the first 6\,h and
hardly at all from 6 to 30\,h. A difference that stops growing indicates that
the two runs follow the same trajectory and differ only in how the state is
read out; a faulty interface would instead produce a difference that keeps
increasing with lead time. Near the tropopause the difference is larger, but
it does not grow either, and it comes from sampling the state on the $\sigma$
layers (see below). These comparisons provide a direct test of the
model-to-JEDI interface and are
useful for identifying implementation errors before observation-space
verification.

Two further interface choices affect the state seen by the operators. For
NeuralGCM, JEDI initially carried the internal $\sigma$-level state rather than
the output of the learned decoder. The internal state was substantially drier
than the model's own decoded output, so all results presented here use the
decoded output. Even so, the decoded state sampled at the $\sigma$-layer
centers does not retain the tropical cold-point structure present in the
decoder's own pressure-level output. This produces a warm bias near 100\,hPa in
the state presented to the observation operators, considered further in
Section~\ref{sec:vertical}.

For AIFS-137, 850\,hPa temperature and wind and 500\,hPa geopotential can be
obtained either from the 137-level state interpolated to pressure levels (with
geopotential reconstructed hydrostatically) or from the single-level fields
predicted by the checkpoint. The two agree closely for
850\,hPa temperature and wind. At 500\,hPa, the reconstructed geopotential has
a larger short-range difference, concentrated over steep orography.
Geopotential reconstruction can thus introduce additional input error for
models without a prognostic geopotential. Because the radiosonde and aircraft
operators used here locate observations in pressure, its effect on the
departures considered in this study is limited.

% ============================================================================
\section{Data and methods}
\label{sec:methods}

\subsection{Experiments}
\label{sec:configs}

All forecasts are initialized from ERA5 \citep{era5} at 00\,UTC on each day from
2 to 31 July 2026 and integrated for 30\,h (Table~\ref{tab:configs}). AIFS is
initialized from the ERA5 analyses at the initial time and 6\,h earlier, on its
native grid; NeuralGCM uses its learned encoder; MPAS is initialized from the
same analysis interpolated to its mesh.

\begin{table}[htbp]
  \centering
  \renewcommand{\arraystretch}{1.3}
  \caption{Configurations.}
  \label{tab:configs}
  \small
  \resizebox{\textwidth}{!}{%
  \begin{tabular}{lccccc}
    \toprule
    & \mpasref{} & \mpasthirty{} & \aifsA{} & \aifsB{} & \ngcm{} \\
    \midrule
    Model                & MPAS v8.2.1 & MPAS v8.2.1 & aifs-single-1.0 & AIFS 137-level \citep{polichtchouk2026} & NeuralGCM 0.7$^\circ$ det. \\
    Grid                 & 120\,km & 120\,km & N320 (${\approx}\,30$\,km) & O96 (${\approx}\,111$\,km) & TL255 (0.7$^\circ$, ${\approx}\,78$\,km) \\
    Levels               & 84 & 84 & 13 (pressure) & 137 (model) & 32 ($\sigma$) \\
    Model top            & 70\,km (${\approx}\,5$\,Pa) & 70\,km & 50\,hPa level & 0.01\,hPa level & $\sigma=0$ (top layer 0--31\,hPa) \\
    Interval between states seen by the operators & 6\,h & 30\,min & 6\,h & 6\,h & 1\,h \\
    Hardware             & CPU & CPU & 1 GPU & 1 GPU & 1 GPU \\
    \bottomrule
  \end{tabular}}
\end{table}

ERA5 is also a training target for the machine-learning models, and it assimilated many of the
observations used for verification. Consequently, departures at short lead
times partly reflect the agreement of the initial ERA5 state with the
observations, rather than independent forecast evolution. This applies to all
configurations, but is particularly relevant when interpreting differences in
the first hours of the forecast, which also include differences in how ERA5 is
mapped to each model's grid.

The 120\,km MPAS configuration was selected to provide a reference for the
observation-processing chain at a resolution comparable to the machine-learning
configurations. It is not intended to represent a state-of-the-art operational
NWP forecast, and comparisons with it should not be interpreted as comparisons
between machine-learning models and an operational NWP model.

\subsection{Observations}
\label{sec:observations}

The observing systems are selected to sample different parts of the
atmospheric column and different sensitivities to temperature, humidity, wind,
the surface and hydrometeors (Table~\ref{tab:obs}). They comprise radiosondes
and aircraft, atmospheric motion vectors (AMVs),
AMSU-A temperature-sounding and MHS humidity-sounding
radiances from MetOp-B and MetOp-C, and the ten infrared channels of the
Himawari-9 AHI imager \citep{bessho2016}.

The observing systems also differ in their temporal sampling. Radiosondes are
launched shortly before 00 and 12\,UTC and therefore occur close to model
output times. AHI is used at one full-disk scan every 6\,h at the synoptic
hours, and the AMV files used contain winds valid at the synoptic hours, whereas aircraft
reports and polar-orbiting radiances sample the trajectory continuously in
time. This distinction matters because a model with widely spaced states
requires temporal interpolation before its trajectory can be compared with
continuously distributed observations.

The AMSU-A weighting functions are broad, so a channel can remain sensitive to
the treatment of the atmosphere above a model top even when its nominal peak
lies below that top. AMSU-A channels 1--3 and 15 and the AHI window channels
are referred to as surface-sensing channels; in the figures, AMSU-A channel 15
is plotted with them, below channel 1. All AHI channels are affected by
cloud, which makes them particularly sensitive to the condensate and cloud
fraction supplied to the radiative transfer operator. MHS channels 1 and 2 are
strongly influenced by the surface and by ice scattering and, since MHS is
scored without sky selection (Section~\ref{sec:sky}), are not included.

\begin{table}[htbp]
  \centering
  \renewcommand{\arraystretch}{1.3}
  \caption{Observations used. The last column lists the configurations that do
    not represent the atmosphere where each observation is most sensitive
    (Table~\ref{tab:configs}). ``Excl.'' marks series excluded in
    Section~\ref{sec:qc}.}
  \label{tab:obs}
  \footnotesize
  \begin{tabularx}{\textwidth}{>{\raggedright}p{2.3cm}>{\raggedright}p{2.0cm}>{\raggedright}p{5.2cm}>{\raggedright\arraybackslash}X}
    \toprule
    Instrument & Channel / variable & Primary sensitivity & Not represented where most sensitive by \\
    \midrule
    Radiosonde & $T$, $q$, $u$, $v$ & temperature, humidity and wind, from the surface to the burst level & above 50\,hPa: AIFS-13; above $\approx$\,16\,hPa: NeuralGCM (top layer) \\
    Aircraft & $T$, $u$, $v$ & temperature and wind, mostly near cruise level and along ascent and descent & none \\
    AMV (SSEC) & $u$, $v$ & wind at an assigned tropospheric height & none \\
    \midrule
    AMSU-A & 1, 2 & surface, column water vapor, cloud liquid & none \\
    (MetOp-B, -C) & 3 & surface, near-surface temperature, cloud liquid & none (excl.\ MetOp-B) \\
    & 4 & lower-tropospheric temperature, surface & none (excl.\ MetOp-C) \\
    & 5 & mid-tropospheric temperature & none \\
    & 6 & upper-mid-tropospheric temperature & none (excl.\ MetOp-B) \\
    & 7, 8 & upper-tropospheric and tropopause temperature & none \\
    & 9 & lower-stratospheric temperature & AIFS-13 (upper part) \\
    & 10 & lower-stratospheric temperature & AIFS-13; NeuralGCM (upper layers) \\
    & 11 & middle-stratospheric temperature & AIFS-13; NeuralGCM (top layer) \\
    & 12 & middle-stratospheric temperature & AIFS-13; NeuralGCM \\
    & 13, 14 & upper-stratospheric temperature & AIFS-13; NeuralGCM; MPAS (damped upper layers) \\
    & 15 & surface, precipitation and ice scattering & none (excl.\ MetOp-B) \\
    \midrule
    MHS & 1, 2 & surface, ice scattering & excluded \\
    (MetOp-B, -C) & 3 & upper-tropospheric humidity, ice scattering & none \\
    & 4 & mid-tropospheric humidity & none \\
    & 5 & lower-tropospheric humidity, surface & none \\
    \midrule
    AHI & 7 & surface, solar reflection by day & none \\
    (Himawari-9) & 8, 9, 10 & upper, middle and lower-middle tropospheric humidity & none \\
    & 11 & surface, low-level humidity & none \\
    & 12 & ozone, stratosphere and surface & excluded \\
    & 13, 14, 15 & surface, low-level humidity & none \\
    & 16 & lower-tropospheric temperature (CO$_2$), surface & none \\
    \bottomrule
  \end{tabularx}
\end{table}

\subsection{Quality control and sample}
\label{sec:qc}

Channels are excluded only for reasons unrelated to forecast performance: those
without usable observations (MetOp-B AMSU-A channels 3 and 15, MetOp-C channel
4), the failed MetOp-B AMSU-A channel 6, AHI channel 12 because of an
unexplained offset in the reference run that may be related to the ozone
profile supplied to the operator, and MHS channels 1 and 2
(Section~\ref{sec:observations}). The resulting sample
contains 50 series: 9 conventional, 26 AMSU-A, 9 AHI and 6 MHS.

A common quality-control procedure is applied to all experiments. Missing or
out-of-domain observations and observations for which the forward operator
fails (rarely) are rejected, in every experiment through the common mask below. For AMSU-A, the channel-use flag is not applied, because it
describes assimilation usage rather than observation quality. Observations that
fail the background check are retained: applying such a check separately to
each forecast would allow each configuration to remove its own largest
departures and would therefore bias the comparison. All configurations are
evaluated on the intersection of their quality-control masks, matched
observation by observation. No bias correction is applied, so the reported
values are raw \ombs{} departures, and the runs apply no cloud screening of
their own.

\subsection{Radiance operators and sky selection}
\label{sec:sky}

\begin{figure}[htbp]
  \centering
  \includegraphics[width=\textwidth]{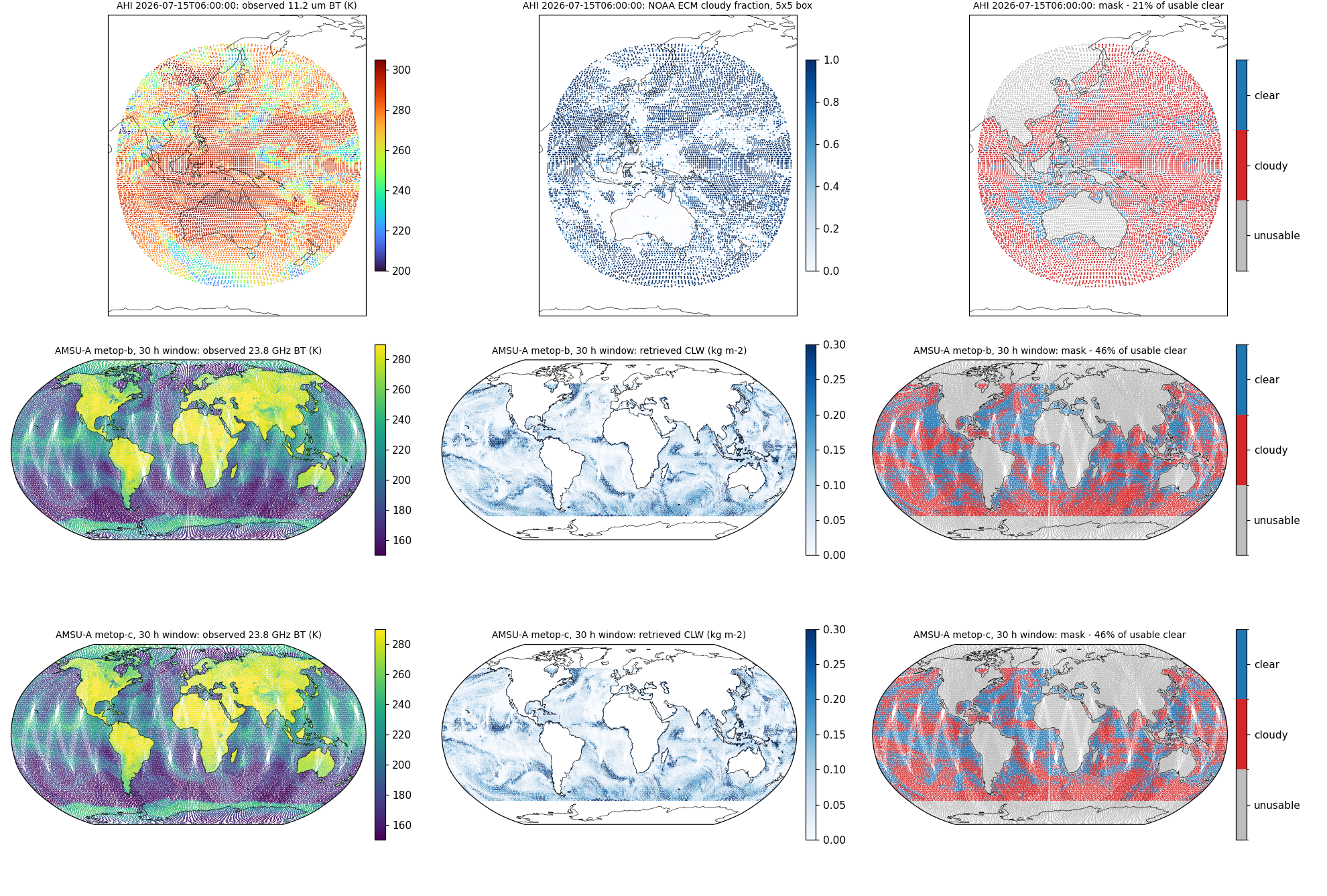}
  \caption{Observations and clear-sky selection for the cycle of 15 July
    2026. Top, from left to right: AHI at 06\,UTC, observed 11.2\,$\mu$m
    brightness temperature (K); fraction of the $5\times5$ pixels around each
    observation that the NOAA enterprise cloud mask classifies as cloudy; and the
    resulting classification (clear, cloudy, unusable). Middle and bottom: AMSU-A
    on MetOp-B and MetOp-C over the 30\,h window, observed 23.8\,GHz brightness
    temperature (K); cloud liquid water retrieved from the observations
    (kg\,m$^{-2}$); and the resulting classification.}
    \label{fig:mask}
\end{figure}

Clear-sky departures are evaluated only for skies independently classified as
clear, with the same sky selection for all forecasts; no model's simulated
observation is used in the classification. Fig.~\ref{fig:mask} shows, for one
cycle, the observations, the quantities used to classify them and the resulting
clear, cloudy and unusable skies, for AHI at one 6-hourly snapshot and for
AMSU-A over the 30\,h window. For AHI, the
NOAA enterprise cloud mask for Himawari-9 \citep{heidinger2020} is used: a sky
is clear if the pixel is clear or probably clear and at most one of the 25
surrounding pixels is cloudy. AMSU-A skies are selected with the cloud liquid
water retrieved from the observed 23.8 and 31.4\,GHz brightness temperatures
\citep{grody2001} and, where 89\,GHz data exist (MetOp-C), an observed
scattering index. Only open-ocean skies equatorward of 60$^\circ$ and away
from coastlines are retained, and AHI observations at large satellite zenith
angles are also excluded. MHS channels 3--5 have no clear-sky selection and are
scored over all skies, including land, with the clear-sky operator; they
remain affected by ice scattering in deep convection.

The NOAA cloud mask is not model-free, since its own tests use NOAA's
operational NWP model fields, but it is independent of every model scored here. A
looser definition of clear for AHI changes the size of the spreads but not the
ordering of the models.

\subsection{Statistics}
\label{sec:metrics}

The departure is $d = y - H(x)$, where $y$ is the observation and $H(x)$ its
model equivalent, computed from the model states that bracket the observation
time and interpolated to the observation location. Because the forecasts are
not cycled, these are forecast departures rather than first-guess departures of
an assimilation system. For each series we compute the mean departure and its
standard deviation $\sigma_d$ as functions of forecast lead time. For radiances, part
of the mean departure would be removed by variational bias correction in an
assimilation system, but only the part that its predictors (scan position,
air mass and similar) can represent; mean departures that depend on the state
of each observed sky, such as those from the model top (Section~\ref{sec:top}) or
cloud (Section~\ref{sec:cloud}), would not, so large means are discussed where
they occur. Models are compared through the relative change in standard
deviation with respect to the reference,
$\Delta\sigma = 100\,(\sigma_m - \sigma_\mathrm{ref})/\sigma_\mathrm{ref}$.

A smaller $\sigma_d$ does not by itself indicate a more accurate state. With
$\sigma_y$ and $\sigma_h$ the standard deviations of the observations and of
their model equivalents, and $\rho$ their correlation,
\begin{equation}
  \sigma_d^2 = \sigma_y^2 + \sigma_h^2 - 2\rho\,\sigma_y\sigma_h ,
  \label{eq:sd}
\end{equation}
which, for a given $\rho$, is smallest when $\sigma_h = \rho\,\sigma_y$, not
when $\sigma_h = \sigma_y$. A forecast that has lost variance can therefore
score better than one with realistic variance and the same correlation. We
report the activity ratio $a = \sigma_h/\sigma_y$, computed over the same
matched sample, as a function of lead time.

Departures are binned by forecast lead time in half-open intervals
$(lo, hi]$, of 30\,min for time series and 6\,h for the scorecards. The
first window contains the contribution of the initialization and of the
representation of the observations, against which later growth is read.

Model differences are evaluated with paired comparisons: the same observations
and forecast cycles are used for each configuration, so variability common to a
cycle is removed from the comparison. Uncertainty is estimated with a moving
block bootstrap over forecast cycles \citep{kunsch1989,politis1992}, which
accounts for their serial correlation: consecutive 30\,h windows share 6\,h of
observations, and the weather persists from one day to the next. Statistics are
kept per cycle, so that any resample of cycles can be combined exactly. Cycles
are resampled in blocks of three consecutive days, wrapping around the end of
the period, 2000 times, with the same days drawn for every experiment, and a
change is called significant when the 2.5--97.5\,\% interval of the resampled
$\Delta\sigma$ excludes zero. Blocks of one or five days give the same
conclusions, and controlling the false discovery rate \citep{benjamini1995} at
5\,\% instead removes only a handful of significant changes.

The primary emphasis is on the magnitude and lead-time dependence of the
differences rather than on statistical significance alone. Because the
comparison is paired, small differences can be statistically significant over
30 cycles, and statistical significance does not by itself imply practical
importance.

% ============================================================================
\section{Results}
\label{sec:results}

All results are for July 2026: 30 daily forecasts initialized at 00\,UTC from
2 to 31 July (25 of them for AHI), each verified over its 30\,h window
(Section~\ref{sec:configs}).

\subsection{Baseline observation-space performance}
\label{sec:baseline}

\begin{figure}[htbp]
  \centering
  \includegraphics[width=0.9\textwidth,height=0.78\textheight,keepaspectratio]{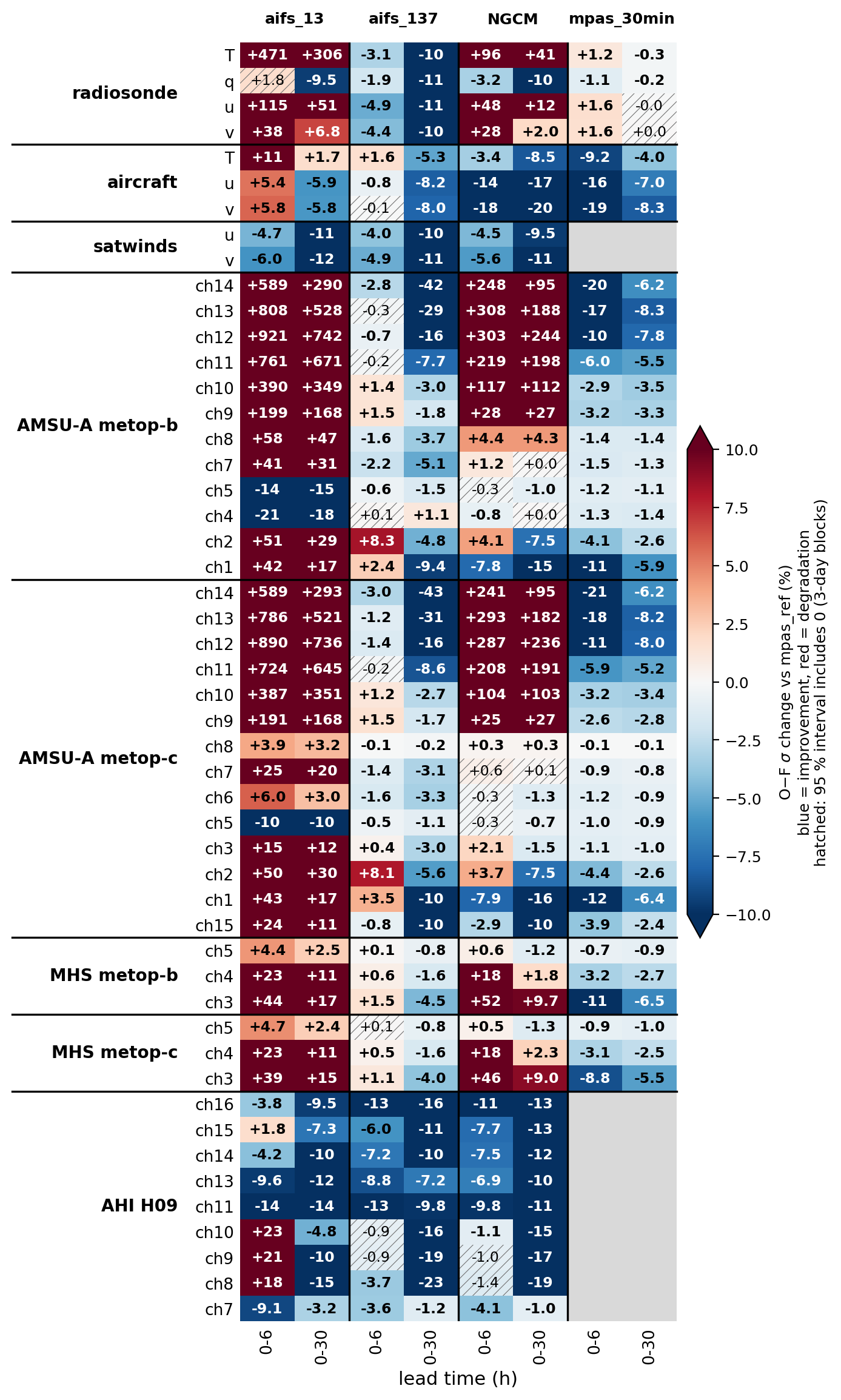}
  \caption{Change in the standard deviation of \ombs{} relative to \mpasref{}
    (\%) for the 50 series, July 2026, in the first lead window (0--6\,h) and averaged over
    the whole window (0--30\,h), for each experiment:
    conventional observations; AMSU-A and AHI over clear skies; MHS
    over all skies; clear-sky operator for all radiances. Blue: smaller
    standard deviation than the reference; red: larger. Hatched cells indicate
    that the 95\,\% confidence interval of the paired block-bootstrap
    difference includes zero (Section~\ref{sec:metrics}).}
  \label{fig:summary}
\end{figure}

Radiances are evaluated with the clear-sky operator: AMSU-A and AHI over clear,
open-ocean skies, and MHS channels 3--5 over all skies. Fig.~\ref{fig:summary}
shows $\Delta\sigma$ for every series and configuration, in the first
6\,h and averaged over the whole window of 30\,h; the full scorecards, by 6\,h lead
window and, for radiosondes and aircraft, by pressure layer, are in
Appendix~\ref{app:scorecards}. In the scorecards the color saturates at
$\pm10\,\%$, while the numbers give the actual changes; numbers in bold are
significant, and hatched cells are those whose 95\,\% confidence interval includes zero.
Nearly every change larger than a few
percent is significant, and the cells where it is not are those with changes
close to zero.

\begin{figure}[htbp]
  \centering
  \includegraphics[width=0.49\textwidth]{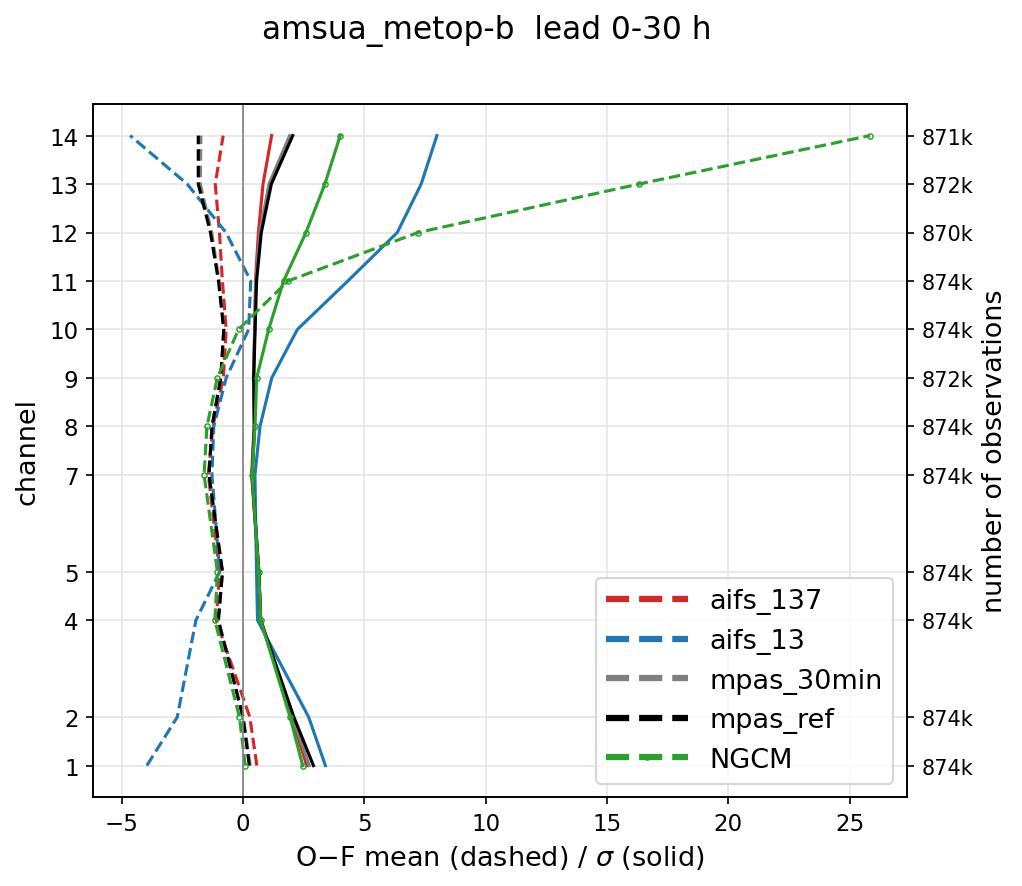}
  \includegraphics[width=0.49\textwidth]{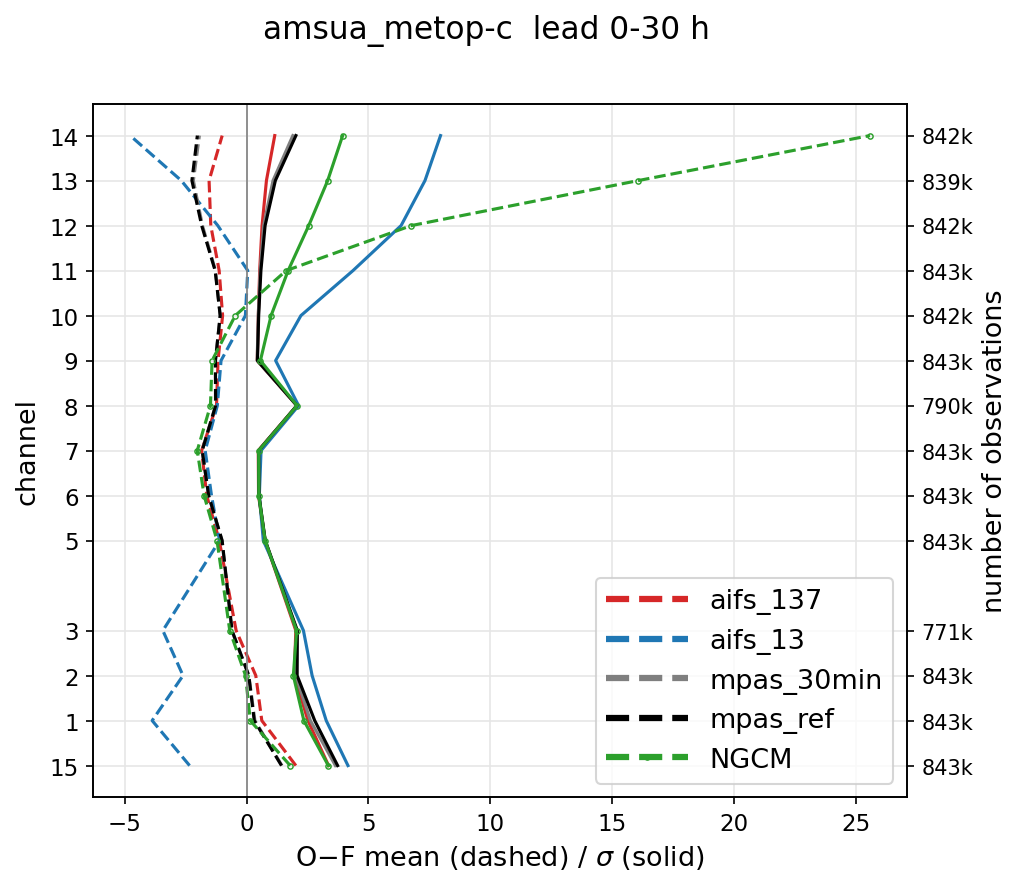}\\[2mm]
  \includegraphics[width=0.49\textwidth]{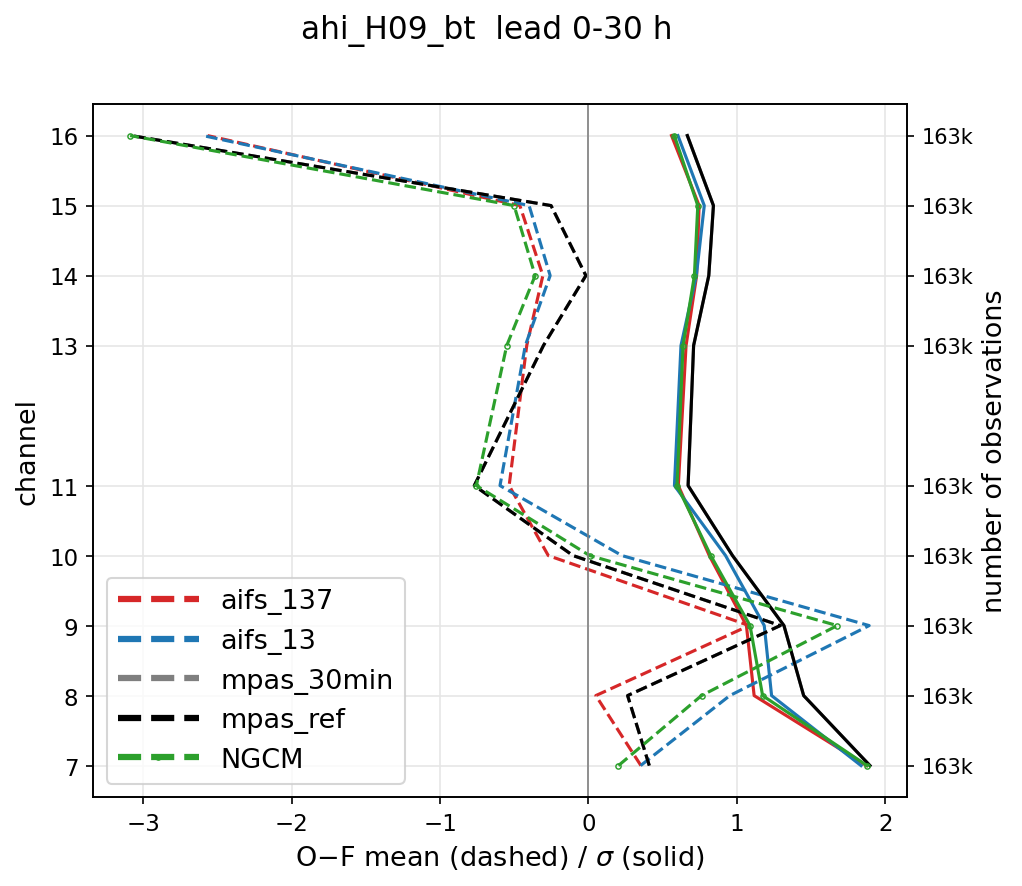}
  \caption{Clear-sky operator, clear skies: \ombs{} mean (dashed) and
    standard deviation (solid) per channel, averaged over all leads, for all
    experiments; AMSU-A on MetOp-B (top left) and MetOp-C (top right), and AHI
    (bottom).}
  \label{fig:clearsky}
\end{figure}

Across clear-sky, over-ocean conditions and below the stratosphere, the machine-learning
configurations produce \ombs{} departures comparable to or smaller than those of
the MPAS reference for most observation types considered
(Figs.~\ref{fig:summary} and~\ref{fig:clearsky}). The largest reductions occur
for aircraft winds with NeuralGCM and for the AHI water-vapor channels. In the
AHI window channels, all configurations are relatively close, while the
water-vapor channels provide greater separation between the forecasts. The
large mean departures of NeuralGCM in AMSU-A channels 12--14 come from its top
layer (Section~\ref{sec:top}).

AIFS-137 has the smallest window-averaged standard deviation of the four forecasts in
more of the series than any other configuration, and after averaging over the
window, its departures are not more than about one percent larger than those of
the reference in any series. Larger degradations occur only in individual
pressure layers or in individual lead windows, mostly the first 6\,h
(Table~\ref{tab:readiness}). This behavior is encouraging, but should not be
interpreted as a general ranking of forecast skill: the MPAS configuration is
used here as a processing-chain reference, and the machine-learning configurations differ
from one another in resolution, vertical representation, training and temporal
sampling.

A notable feature of the scorecards is the lead-time dependence of the
differences. For most series, $\Delta\sigma$ decreases with lead time: the
relative advantage of the machine-learning configurations is often established after the
first 6\,h rather than at initialization.

For AIFS-13 and, to a lesser extent, NeuralGCM, this decrease starts from a
positive value in several series: their departures are larger than those of the
reference during the first 6\,h but smaller at later leads. The effect is particularly visible in aircraft
temperature and the AHI water-vapor channels for AIFS-13, and in MHS channels
3--4 and the radiosondes for both. AIFS-137 shows a weaker initial degradation,
confined to AMSU-A channels 1--2 and to lower- and mid-tropospheric temperature
from radiosondes and aircraft.
The pattern is consistent with an adjustment of the model state away from the
ERA5 initial condition.
Because the beginning of an assimilation window is especially important for
cycling applications, this initial behavior warrants further investigation even
though it has a smaller effect on the window-averaged statistics. The remaining
exceptions involve AIFS-13 in the surface-sensing and upper-tropospheric AMSU-A
channels, and all configurations except AIFS-137 in the stratosphere, which we
examine in the following sections.

Near-surface temperature is also well represented, despite the 6\,h step of the
AIFS forecasts. Daytime and nighttime temperature departures at pressures above
900\,hPa are similar in magnitude for all configurations, and the AIFS
configurations have smaller standard deviations than the reference for the
radiosonde and aircraft samples (Table~\ref{tab:nearsurface}). Day and night are
defined by the local solar zenith angle at the observation. The aircraft
standard deviations near the surface are much larger than for aircraft as a
whole, consistent with the inclusion of reports that are retained by our QC,
which applies no background check, but would be screened out by operational
systems.
These results provide no evidence, in this experiment, of a
substantial degradation of the diurnal cycle near the surface.

\begin{table}[htbp]
  \centering
  \renewcommand{\arraystretch}{1.3}
  \caption{Temperature \ombs{} mean $\pm$ standard deviation (K) at $p >
    900$\,hPa, day and night, all cycles and lead times.}
  \label{tab:nearsurface}
  \small
  \begin{tabular}{lcccc}
    \toprule
    & \mpasref{} & \aifsA{} & \aifsB{} & \ngcm{} \\
    \midrule
    Radiosonde, day   & $+0.52 \pm 2.04$ & $+0.10 \pm 1.52$ & $+0.30 \pm 1.66$ & $+0.59 \pm 1.83$ \\
    Radiosonde, night & $+0.81 \pm 2.15$ & $+0.05 \pm 1.71$ & $+0.50 \pm 1.72$ & $+0.32 \pm 1.79$ \\
    Aircraft, day     & $-0.38 \pm 3.86$ & $-0.49 \pm 3.56$ & $-0.36 \pm 3.60$ & $-0.08 \pm 3.52$ \\
    Aircraft, night   & $+0.01 \pm 4.02$ & $-0.42 \pm 3.62$ & $-0.15 \pm 3.66$ & $-0.14 \pm 3.68$ \\
    \bottomrule
  \end{tabular}
\end{table}

\subsection{Forecast activity}
\label{sec:activity}

Machine-learning forecasts trained with mean-squared-error objectives can become
progressively smoother with lead time \citep{bonavita2024,benbouallegue2024}.
By Eq.~(\ref{eq:sd}), such smoothing can reduce \ombs{} variability even when
the forecast is not more accurate, so the smaller departures of
Section~\ref{sec:baseline} cannot be interpreted from the \ombs{} standard
deviation alone. The distinction matters for data assimilation: a background
whose variance decreases through the window is inconsistent with
background-error covariances estimated for a model with realistic variability.
We therefore use the activity ratio, which compares the variability of the
model equivalents with that of the observations; a decreasing ratio indicates
that the forecast is becoming less variable relative to the observations.

\begin{figure}[htbp]
  \centering
  \includegraphics[width=0.49\textwidth]{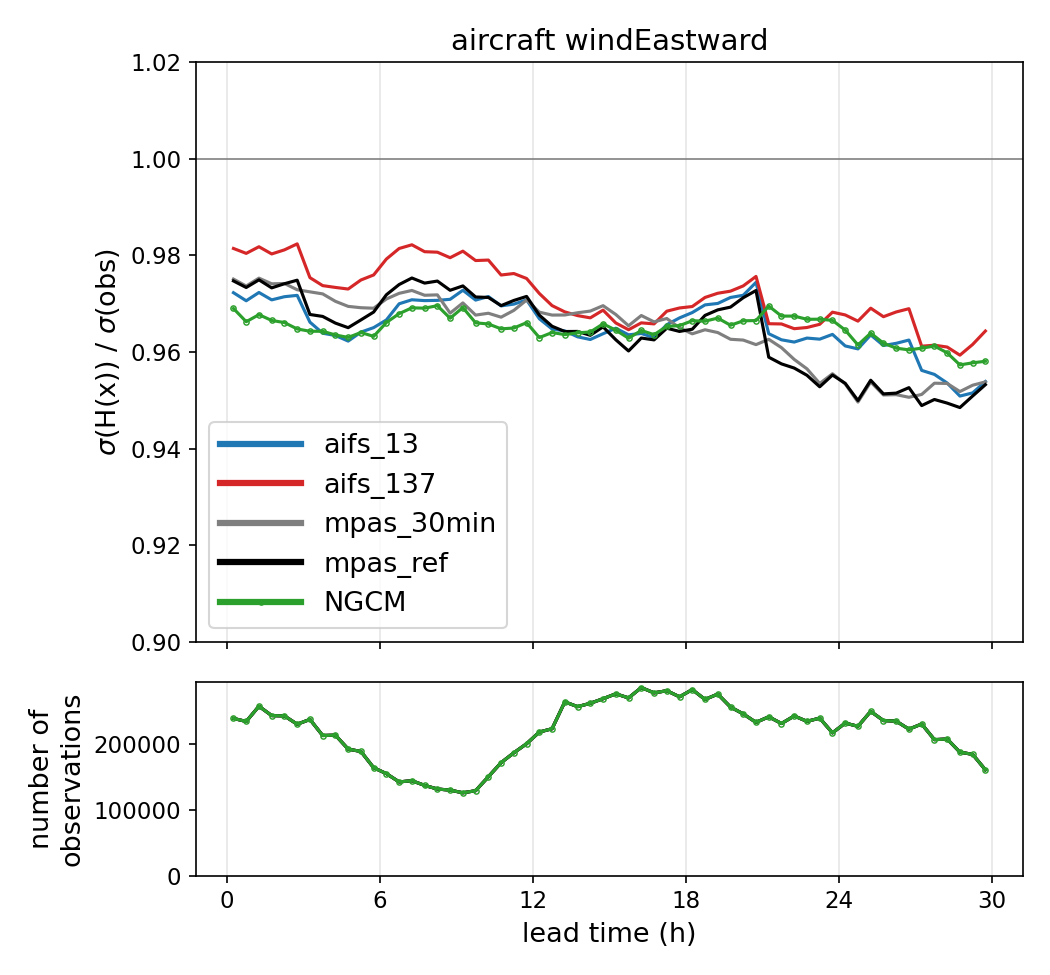}
  \includegraphics[width=0.49\textwidth]{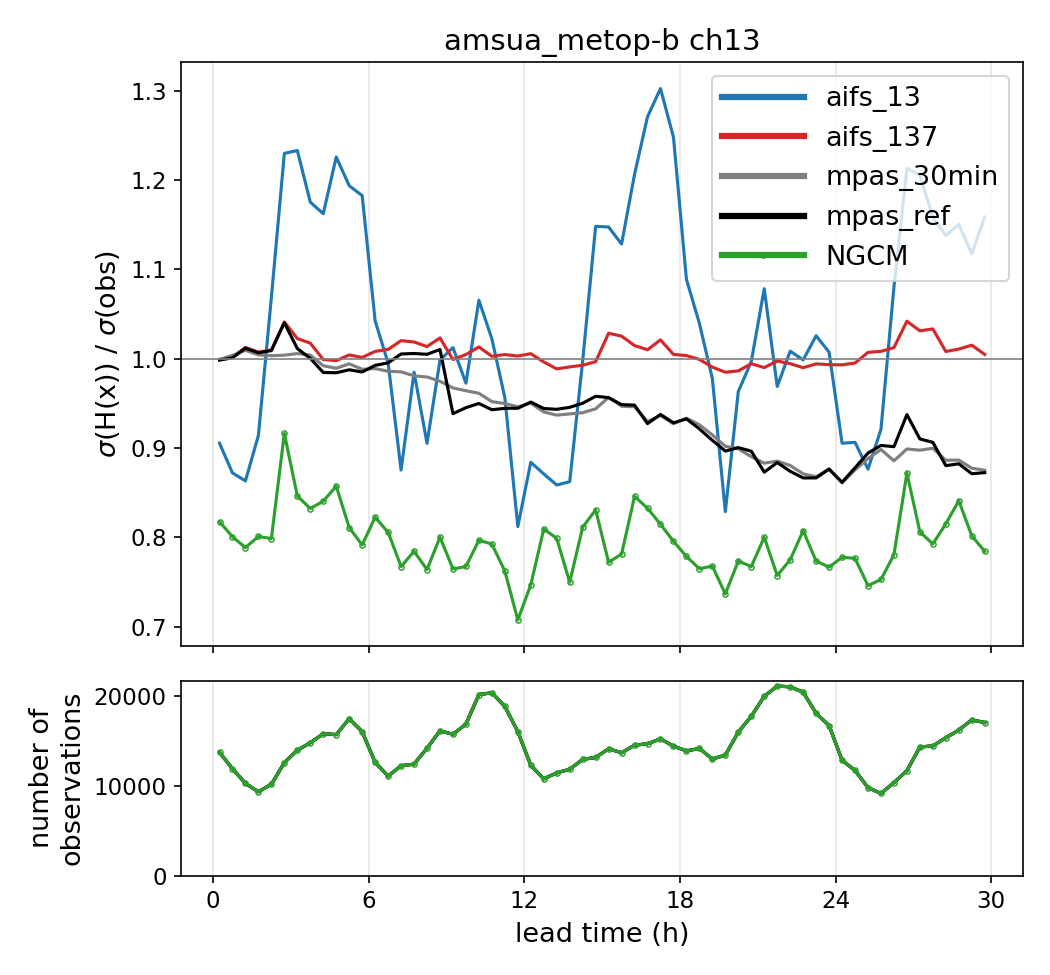}
  \caption{Activity ratio $\sigma_h/\sigma_y$ as a function of lead time, in
    30\,min windows, for aircraft eastward wind (left) and AMSU-A MetOp-B
    channel 13 over clear skies (right). A decreasing ratio indicates a loss
    of forecast variance. Bottom panels: number of observations.}
  \label{fig:activity}
\end{figure}

Over the 30\,h forecast period, the diagnostic does not show a pronounced loss
of forecast activity in the machine-learning configurations (Fig.~\ref{fig:activity}). For
aircraft wind, the activity ratio remains close to one for all configurations
and decreases only slowly with lead time, and that of AIFS-137 stays at or
above the reference throughout the window. Across the 50 series, the change
in activity between the first and last lead windows is small for all
configurations.

These results indicate that the smaller \ombs{} standard deviations of the machine-learning
configurations cannot be explained simply by a progressive damping of forecast
variability. With the activity similar, Eq.~(\ref{eq:sd}) attributes a smaller
$\sigma_d$ to a closer correlation with the observations. The diagnostic does
not, however, show that the machine-learning states are better in every respect, and the
smoothing known for these models may develop over longer ranges than those
considered here.

The upper-atmospheric channels behave differently and are informative about
the treatment of the upper atmosphere (Section~\ref{sec:top}). In the upper
stratospheric AMSU-A channels, the reference loses activity steadily through the
window, because of the damping applied in its upper layers (Section~\ref{sec:top}), while
AIFS-137 keeps an activity ratio close to one. NeuralGCM has a low activity in
channels 10--13 from the start, without a trend, as expected from a coarse top
layer, and AIFS-13, whose state above its top is climatology, has activity
ratios above one. In MHS channels 3--4, AIFS-13 and NeuralGCM show reduced
activity at the start of the forecast that recovers with time, consistent with the
initial adjustment identified in Section~\ref{sec:baseline}.

\subsection{Vertical representation}
\label{sec:vertical}

AIFS-137 generally has smaller departure standard deviations than AIFS-13, with
the largest differences in the upper troposphere and stratosphere. AIFS-13
performs worse than the reference in AMSU-A channels 7--8 and in radiosonde
temperature and wind between 50 and 250\,hPa (Fig.~\ref{fig:pressure} in
Appendix~\ref{app:scorecards}), where its small number of pressure levels gives
limited resolution of the tropopause and of the peaks of several weighting
functions. By contrast, the series in which AIFS-13 performs similarly to or
better than AIFS-137 (AMSU-A channels 4--5, the AMVs and AHI channels 7, 11, 13
and 14) are in the lower troposphere or near the surface.

Below about 250\,hPa, the radiosonde departures of AIFS-13 and AIFS-137 become
similar after the first 6\,h. The surface-sensing AMSU-A channels are an
exception: there AIFS-13 has substantially larger mean departures than the
other configurations. Overall, the results are consistent with finer vertical
representation improving the fit to observations that are sensitive to
vertical structure. Because the two AIFS configurations also differ in
horizontal resolution, training and checkpoint configuration, their comparison
cannot isolate the effect of vertical resolution.

NeuralGCM illustrates a different vertical limitation. Its 32 $\sigma$ layers
do not fully resolve the tropical cold point, and the state supplied to the
operators is too warm near 100\,hPa. Radiosonde temperature departures between
50 and 250\,hPa are correspondingly larger than those of the reference,
particularly in the first forecast window. Because the decoder's pressure-level
output keeps a stronger cold point than the $\sigma$-level state supplied to
JEDI (Section~\ref{sec:validation}), part of this difference may come from the
representation presented to the operators rather than from the NeuralGCM
trajectory itself. Comparing the model's own pressure-level output directly
with the observations would separate the two.

\subsection{Model top}
\label{sec:top}

\begin{figure}[htbp]
  \centering
  \includegraphics[width=0.49\textwidth]{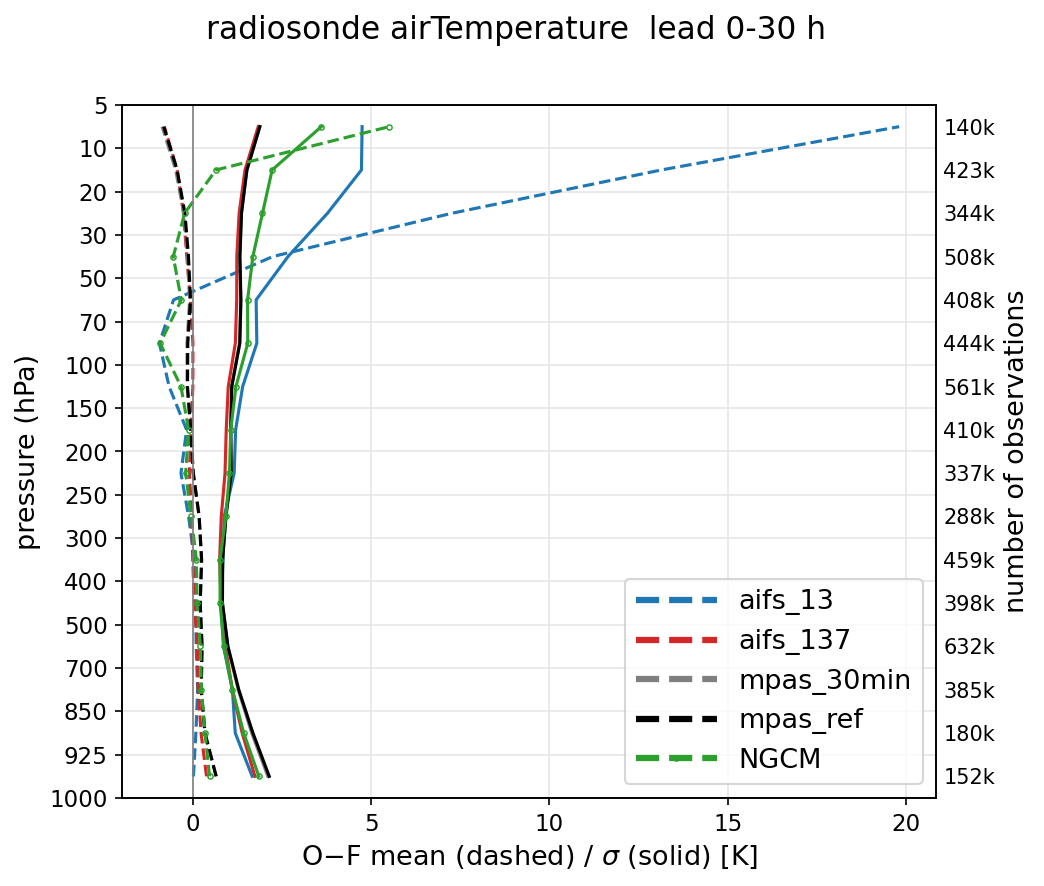}
  \includegraphics[width=0.49\textwidth]{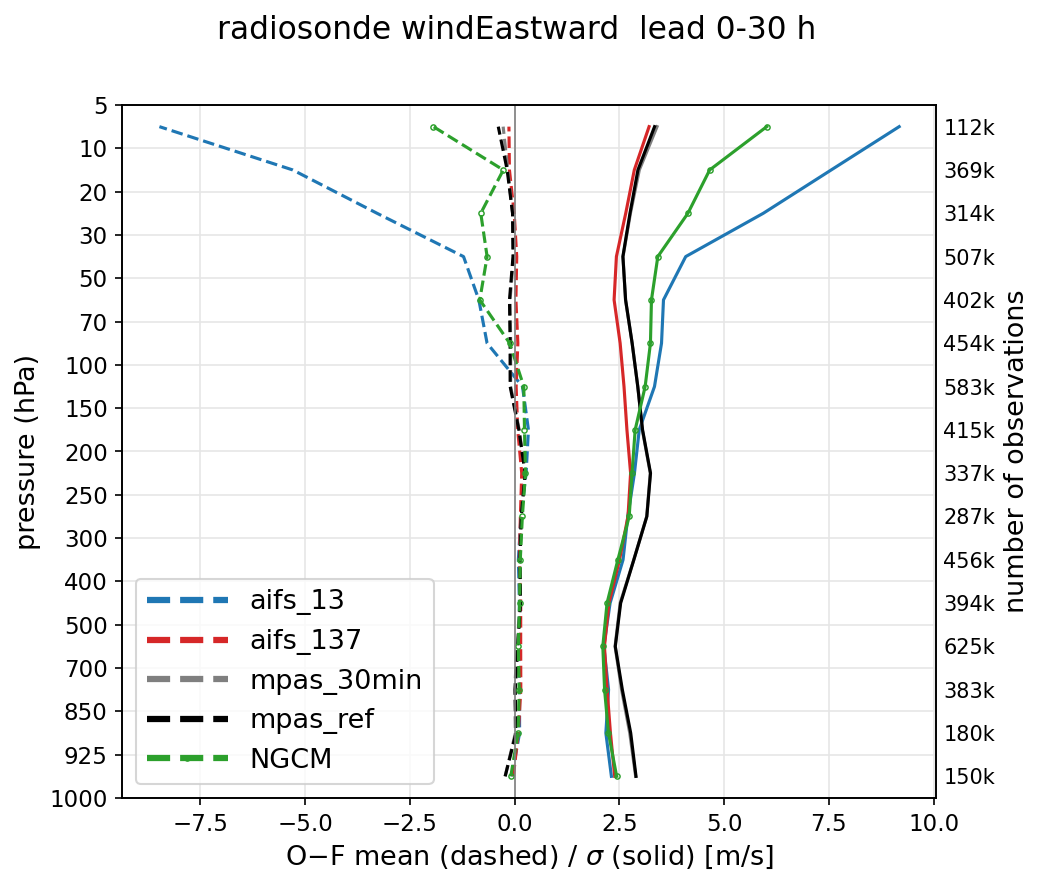}
  \caption{Radiosonde \ombs{} mean (dashed) and standard deviation (solid) by
    pressure layer, for temperature (left) and eastward wind (right), averaged
    over all cycles and lead times.}
  \label{fig:sondes}
\end{figure}

\begin{figure}[htbp]
  \centering
  \includegraphics[width=0.49\textwidth]{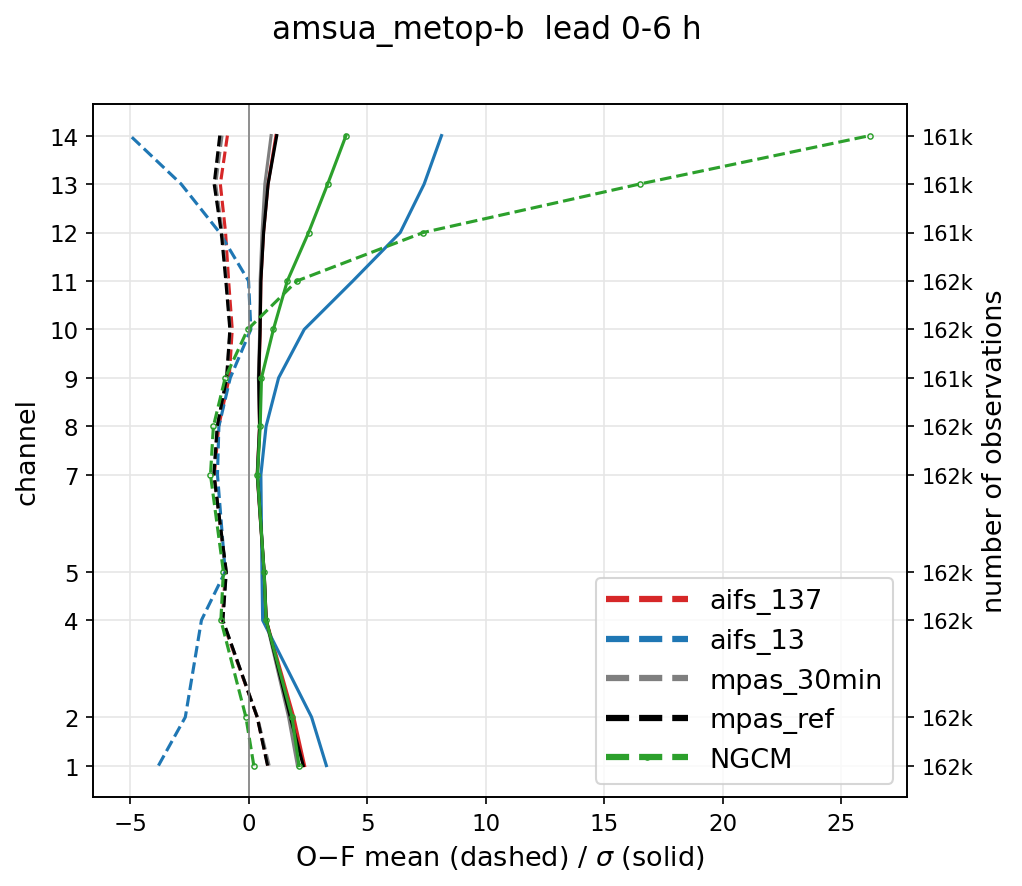}
  \includegraphics[width=0.49\textwidth]{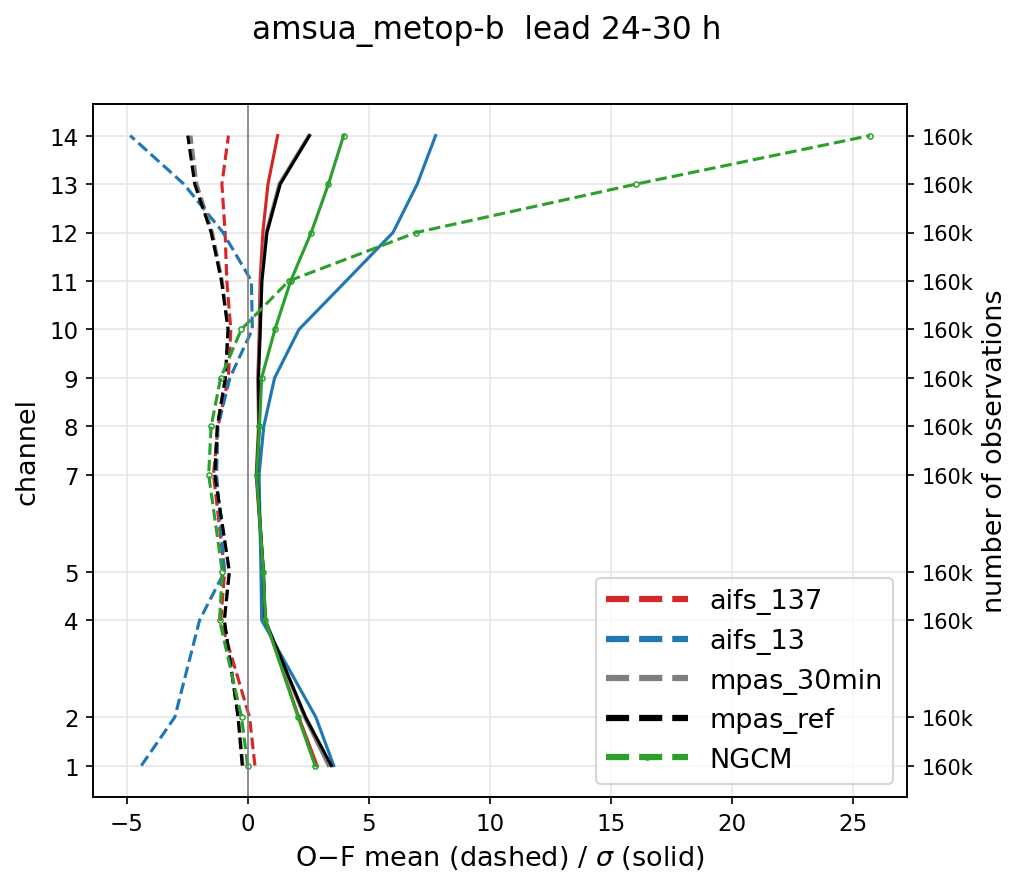}
  \caption{AMSU-A MetOp-B \ombs{} mean (dashed) and standard deviation (solid)
    by channel in the first (0--6\,h, left) and last (24--30\,h, right) lead
    windows, clear skies, clear-sky operator.}
  \label{fig:amsua-lead}
\end{figure}

The largest differences between the configurations occur in the stratosphere,
where the model tops and their treatment by the observation operators become
important (Tables~\ref{tab:inputs} and~\ref{tab:obs};
Figs.~\ref{fig:sondes} and~\ref{fig:amsua-lead}). These differences should be
interpreted primarily as limitations of the representation of the upper
atmosphere rather than as differences in forecast evolution below the model
top. The reference is itself affected: although its top, near 70\,km, lies
above the levels seen by all the observations used here, MPAS damps vertical
motion above 20\,km (about 55\,hPa), increasingly with height, and the
horizontal wind above about 47\,km (about 1\,hPa). The first covers the levels
seen by AMSU-A channels 10--14; the second lies just above the peak of
channel 14 but within the upper part of its weighting function.

AIFS-13 has its top level at 50\,hPa, and its top layer is bounded by an
interface at 25\,hPa. Above that interface, CRTM completes the profile with a
standard-atmosphere climatology, which provides a reasonable mean profile but
does not represent forecast variability. Consequently, the standard deviations
of AMSU-A channels 11--14 are several times larger than those of AIFS-137, and
radiosonde temperature departures above 50\,hPa increase with height
(Fig.~\ref{fig:sondes}), whereas below about 250\,hPa all configurations are
close. AMSU-A
channel 9 is also affected because its weighting function extends above the
model top.

NeuralGCM extends to the top of the atmosphere but represents it with a single
broad top layer extending to about 31\,hPa. Because its top interface is at
zero pressure, CRTM adds no climatology, and the single temperature of that
layer, valid near its center at about 16\,hPa, is used all the way to the top
of the atmosphere. This places a
lower-stratospheric temperature into a region where the observations are
sensitive to the warmer stratopause, producing large positive mean departures
in AMSU-A channels 12--14 and degrading channels 9--11.

The contrast between these configurations shows that a model can produce
acceptable tropospheric departures while remaining unsuitable for observations
that are sensitive to the atmosphere near or above its model top. These errors
do not increase systematically with lead time, which further supports an
interpretation based on the state representation rather than on forecast error
growth.

AIFS-137 has the smallest departures above 50\,hPa. During the first 6\,h,
however, its standard deviations in AMSU-A channels 12--14 are similar to those
of the reference, and the 30\,min MPAS configuration has smaller departures than both
(Fig.~\ref{fig:amsua-lead}). The window-averaged advantage of AIFS-137 develops because
the MPAS departures increase through the forecast window, whereas those of
AIFS-137 remain comparatively stable. The activity diagnostic indicates that
AIFS-137 retains its variability over this period, so its lower window-averaged
standard deviation is not explained by a loss of variability. The reference,
in contrast, loses variability in these channels as its departures grow,
because of the damping applied in its upper layers: both the loss of activity
and the growth of the departures increase from channel 11 to channel 14, as the
damping strengthens with height, and are largest in channel 14, whose weighting
function also reaches the damping of the horizontal wind. The advantage of
AIFS-137 in these channels is therefore partly a property of the reference's
upper boundary treatment rather than of its forecast below. The damping of
vertical motion also covers the radiosonde layers above about 55\,hPa, where the
advantage of AIFS-137 over the reference likewise grows with lead time.

\subsection{Temporal interpolation}
\label{sec:timeinterp}

The observation operators evaluate the forecast trajectory at observation
times. When the model states are several hours apart, linear temporal
interpolation adds a source of \ombs{} error that is independent of the
underlying forecast quality.

\begin{figure}[htbp]
  \centering
  \includegraphics[width=0.6\textwidth]{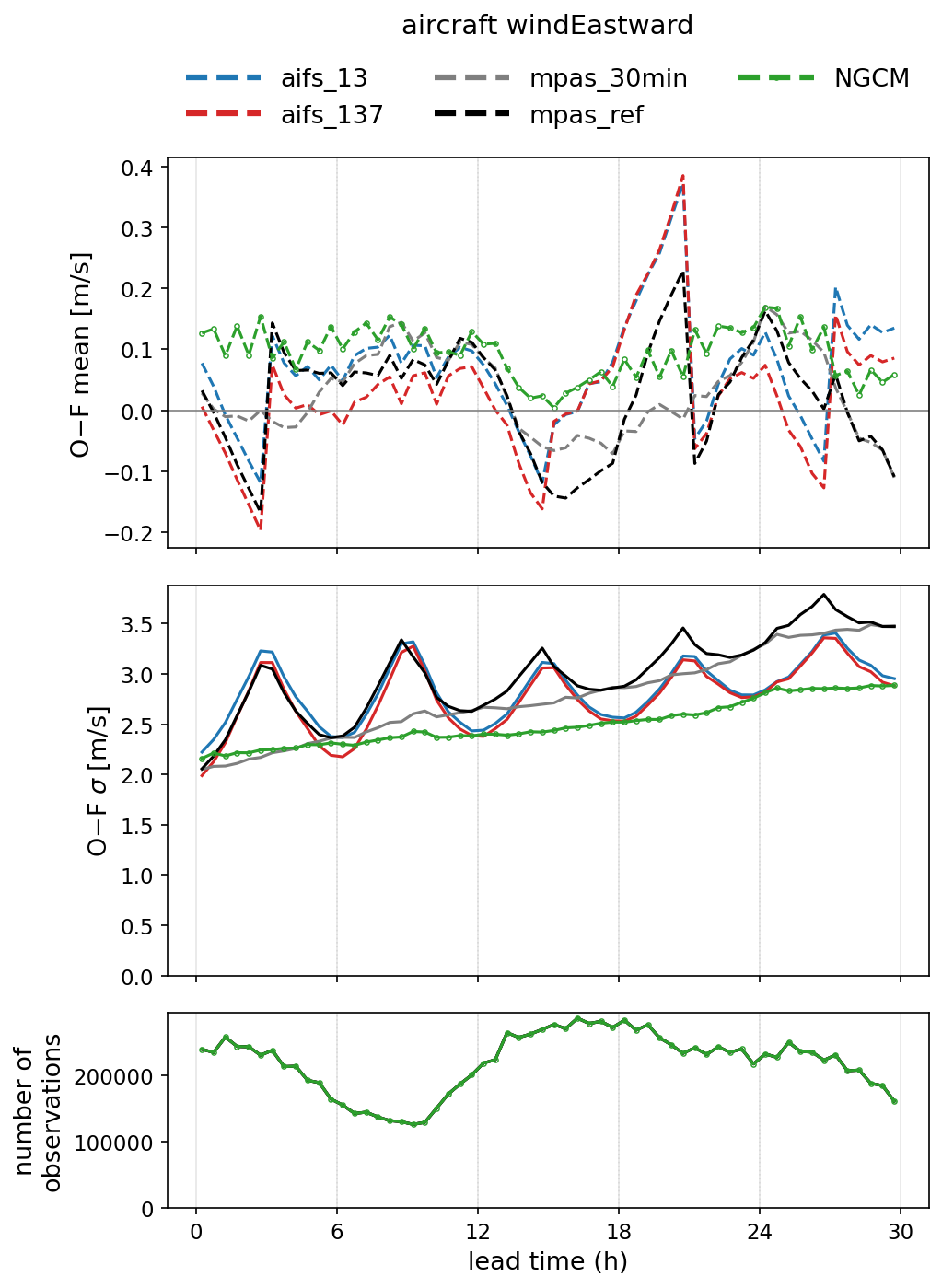}
  \caption{Aircraft eastward wind \ombs{} mean (top), standard deviation
    (middle) and number of observations (bottom) as a function of lead time.
    \mpasref{} and both AIFS configurations provide 6-hourly states,
    \mpasthirty{} 30\,min states and
    \ngcm{} hourly states.}
  \label{fig:aircraft}
\end{figure}

This effect is evident in the aircraft-wind departures (Fig.~\ref{fig:aircraft}).
The configurations supplied with 6-hourly states (MPAS and both AIFS
configurations) show a pronounced periodic structure in the departure standard
deviation, smallest near the state times and largest about midway between
them. The 30\,min MPAS configuration and the hourly NeuralGCM trajectory do not show
this oscillation.

Because the 30\,min MPAS experiment uses the same forecast as the 6-hourly
reference, the difference between the two isolates the effect of temporal
sampling (\mpasthirty{} in Fig.~\ref{fig:summary}). Reducing the interval from
6\,h to 30\,min decreases the departure standard deviation for nearly all the
series it can affect (AHI and the AMVs, valid at the state times, are unchanged
by construction). The largest changes occur for aircraft winds, the
stratospheric AMSU-A channels, AMSU-A channel 1 and MHS channel 3. Radiosondes,
which are concentrated near the synoptic times, are essentially unaffected.

When the AIFS configurations are compared with the 30\,min MPAS configuration rather
than the 6-hourly reference, roughly half of the median window-averaged advantage of
AIFS-137 disappears. Its advantage in the stratospheric channels remains, so
temporal interpolation does not explain all of the difference. NeuralGCM, with
hourly states, has smaller aircraft-wind departures than even the 30\,min MPAS
configuration, so temporal sampling is not the only factor in its \ombs{} statistics
either.

These results show that a significant degradation can arise
from the low temporal sampling of the forecast trajectory, and that, for observations
distributed continuously in time, it can be reduced by higher resolution in time.

\subsection{Variables not carried by the model: cloud}
\label{sec:cloud}

When an observation operator requires a variable that is absent from the model
state, the resulting departures can be dominated by the representation chosen
for that missing variable. Cloud provides the clearest example in this study,
because infrared radiances are highly sensitive to the presence and vertical
distribution of condensate.

The AIFS configurations do not predict condensate. In the present experiment it
is supplied by the humidity-based diagnostic described in
Section~\ref{sec:design}, and the cloud fraction passed to the operator is one.
AIFS-13 does output total (low-, middle- and high-level) cloud cover as
diagnostic variables, but these describe the cloud over thick layers of the
atmosphere rather than on each model level where the operator needs it, and
they were not used here; AIFS-137 outputs no cloud information.

\begin{figure}[htbp]
  \centering
  \includegraphics[width=\textwidth]{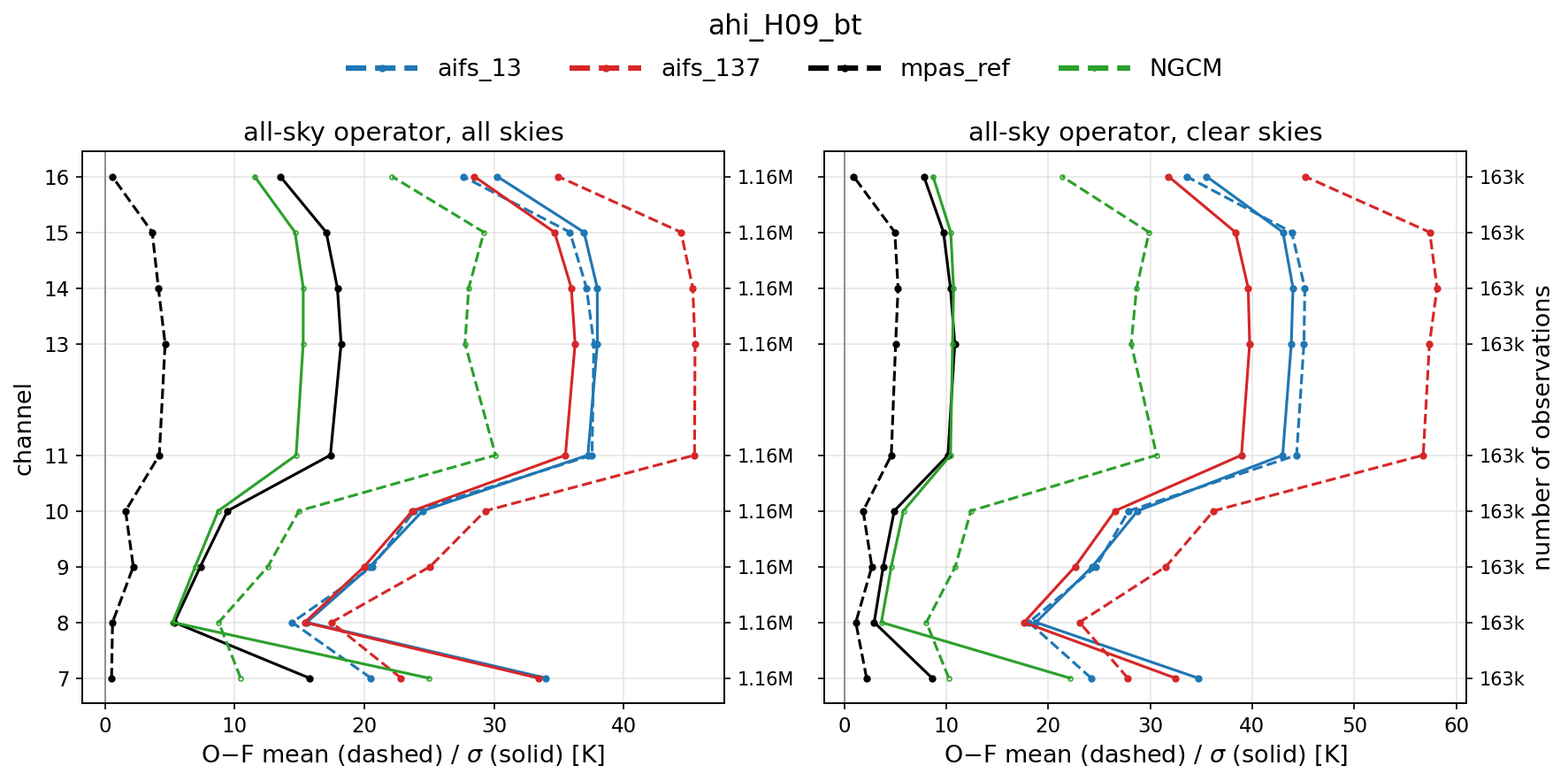}
  \caption{AHI \ombs{} mean (dashed) and standard deviation (solid) by channel
    under the all-sky operator, over all skies (left) and over the clear skies (right).}
  \label{fig:sceneresponse}
\end{figure}

With the all-sky operator applied to all skies, the AHI window-channel
departures of both AIFS configurations have about twice the standard deviation
of the MPAS reference and mean departures of tens of kelvin
(Fig.~\ref{fig:sceneresponse}). The larger
AIFS-137 offset is consistent with the per-layer cap of the diagnostic, since
the total condensate path increases with the number of moist layers. Errors of
this size are not supported by the other observation types: radiosonde
temperature and microwave-sounder departures show nothing comparable.

The effect can be isolated without another forecast integration by comparing
all-sky departures over all skies with those over skies independently
classified as clear (Fig.~\ref{fig:sceneresponse}). For MPAS, removing cloudy
skies reduces the infrared spread, as expected when part of the error arises
from the forecast placement of cloud. For both AIFS configurations, the spread
instead increases (AIFS-13 in every channel, AIFS-137 in every channel but 7),
and so do the mean departures, because the operator continues to impose
overcast conditions on clear skies. The clear-sky operator removes
the artifact for all configurations.

This experiment shows that a missing model variable can dominate
observation-space verification. In such cases the resulting departures should
not be interpreted as forecast errors; they diagnose the combined effect of the
missing variable and the prescription used to supply it, and the error is
invisible in reanalysis space, where the variable is not verified. A physics-based
or AI-learned condensate and cloud-fraction treatment would be required before all-sky
radiances could be used to evaluate AIFS forecast quality or considered in an
assimilation system.

NeuralGCM provides a complementary example, because it predicts cloud liquid water
and ice. Its all-sky spread decreases when cloudy skies are removed, and is
comparable to that of MPAS for most AHI channels, the exception being channel 7,
the channel most sensitive to the surface and, in daytime, to solar
contributions. However, its mean departures remain large in both window and
water-vapor channels and persist in the skies classified as clear. Reproducing
the observed spread therefore does not guarantee an accurate mean radiance.

NeuralGCM does not predict a cloud fraction, and the operator, configured in
the same way for all models, assumes complete cloud cover in every layer that
contains condensate. Since all models are treated alike in this respect, the
differences between them come from how their condensate is distributed. Because
the infrared opacity of a layer saturates with its condensate path, a small
grid-box-mean amount spread as an overcast layer over the whole field of view
is far more opaque than the same amount concentrated in a few cloudy boxes.

The three models represent three different distributions:
\begin{itemize}
  \item \emph{MPAS: condensate confined to saturated air.} Microphysics
    produces grid-scale cloud water and ice only in saturated boxes, and almost
    none elsewhere, which is close to what a cloud fraction of one assumes. Over
    the skies the cloud mask classifies as clear, its condensate
    has a small impact on the simulated window-channel brightness temperature.
  \item \emph{NeuralGCM: widespread trace condensate.} It is trained on
    the ERA5 cloud liquid and ice contents, which are grid-box means of a model
    with a prognostic cloud fraction and are therefore small but non-zero in
    partly cloudy boxes; a learned model trained on them rarely produces exact
    zeros. Spread as overcast, this becomes a uniform veil: the NeuralGCM
    condensate lowers the simulated window-channel brightness temperature by
    more than 10\,K in almost all of the skies classified as clear, by a
    similar amount in every latitude band, including subtropical subsidence regions,
    and much less in the upper-tropospheric water-vapor channel, indicating that
    most of the condensate represents low- and mid-level cloud.
  \item \emph{AIFS: widespread condensate in humid regions.} The diagnostic places
    condensate in every layer whose relative humidity exceeds a threshold well
    below saturation. Its effect in clear skies follows humidity: it is largest
    in the moist tropics and small at dry high latitudes, and it is large in the
    water-vapor channels as well, indicating that much of the diagnosed condensate
    represents high cloud near the tropopause.
\end{itemize}

Checkpoints that predict cloud liquid water, ice, and cloud cover on each model
level, all of which are available in ERA5, would allow a predicted cloud
fraction to be passed to the operator, as is done for the other model
variables.

\subsection{Land surface variables}
\label{sec:land}

Surface-sensing radiances over land and sea ice depend on quantities including
skin temperature, surface emissivity, soil moisture and snow cover. These are
only partly available in machine-learning models (Table~\ref{tab:inputs}),
so the machine-learning configurations use model-independent
defaults for some surface properties,
whereas the MPAS reference uses more detailed surface information. The analysis
is consequently restricted to open-ocean skies for the surface-sensing AMSU-A
and AHI channels, and these channels are not used over land to assess the machine-
learning forecasts, because differences in surface inputs would prevent a clean
comparison of the atmospheric forecast. The exception is MHS channels 3--5, which
are scored over all surfaces (Section~\ref{sec:sky}); their weighting functions
peak in the troposphere, but channel 5 keeps some sensitivity to the surface in
dry atmospheres, so part of its departures over land may reflect the surface
inputs. Of all AMSU-A and AHI skies, only
approximately $24\,\%$ and $14\,\%$, respectively, remain after land, coast,
zenith-angle and cloud screening. The limited treatment of surface variables is
therefore a limitation of the current models and interface rather than a demonstrated
forecast deficiency.

% ============================================================================
\section{Discussion and conclusions}
\label{sec:conclusions}

We have implemented and evaluated a model-agnostic interface through which
machine-learning forecast models can be integrated into the JEDI
observation-processing framework. The interface allows a model to provide its
state and state-advance method, while JEDI controls the forecast trajectory and
applies common observation operators and quality-control procedures. This allows
us to evaluate models with substantially different design against the same
observations and diagnostics.

Across the observing systems examined here, the machine-learning configurations
produce forecast departures comparable to or smaller than those of an MPAS
reference in clear-sky, over-ocean conditions below the
stratosphere. The forecast-activity diagnostic indicated that these smaller
departures are not simply due to a progressive loss of forecast variance. Within
these configurations, the results provide evidence of close agreement with
the observations.

Outside of these regimes, the results show that observation-space performance
depends on both the forecast state and how that state is presented
to the observation operator. Vertical representation affects observations
sensitive to the upper troposphere and tropopause, and the model top strongly
controls departures in the stratosphere. Providing model states only every 6\,h
also introduces measurable temporal-interpolation errors. Finally, variables
absent from the model state can dominate results when they are required by the
observation operator. The cloud-related evaluations provide the clearest example:
for AIFS, the humidity-based condensate diagnostic produces large all-sky
infrared departures, whereas NeuralGCM predicts condensate and
produces a more realistic spread but remains sensitive to the
representation of condensate and cloud fraction in the observation operator.
These effects would not necessarily be
apparent from verification against available reanalysis variables alone.

Table~\ref{tab:readiness} summarizes these results in terms of observation-space
compatibility for each configuration. An observation type is classed as
passing the observation-space screening criteria relative to the MPAS reference
when all of the following criteria are met
for each of its series:
\begin{itemize}
  \item{} in no 6\,h lead window is its departure standard deviation more than 5\,\%
larger than that of the reference, with the difference supported statistically
(i.e., the bootstrap interval excludes zero);
  \item{} The standard deviation of forecast departures does not increase
through the window in a manner indicative of degradation;
  \item{} its mean departure differs from that of the reference
by less than the reference standard deviation.
\end{itemize}

In the results presented here, every change of more than 5\,\% that determines a
table entry is significant. The second criterion is also satisfied by all series: where
$\Delta\sigma$ changes with lead time, it decreases. Observation types that do not meet
these criteria are classified according to the causes identified
in Section~\ref{sec:results}. These thresholds are study-specific screening
criteria, not general standards for data assimilation.

\begin{table}[htbp]
  \centering
  \renewcommand{\arraystretch}{1.3}
  \caption{Observation-space compatibility of each configuration with the
    reference, according to the screening criteria in the text, evaluated
    on the 6\,h windows of the full scorecards (Figs.~\ref{fig:scorecard}
    and~\ref{fig:pressure}, Appendix~\ref{app:scorecards}).}
  \label{tab:readiness}
  \footnotesize
  \begin{tabularx}{\textwidth}{>{\raggedright}p{3.6cm}*{3}{>{\raggedright\arraybackslash}X}}
    \toprule
    Observations & AIFS-13 & AIFS-137 & NeuralGCM \\
    \midrule
    Radiosonde, $p > 250$\,hPa ($T$, $q$, $u$, $v$) & poorer in the first 6\,h ($T$, $q$, $u$, $v$; $T$ at 400\,hPa until 12\,h) & marginal ($T$ at 850\,hPa in the first 6\,h) & poorer in the first 6\,h ($T$ at 300--500\,hPa) \\
    Radiosonde, 50--250\,hPa & poorer than reference (vertical representation) & passes criteria & poorer than reference in all windows; interface-limited \\
    Radiosonde, $p < 50$\,hPa & not usable (above model top) & passes criteria & requires improved top \\
    \midrule
    Aircraft & poorer for $T$ at 200--250\,hPa until 18\,h & poorer for $T$ at 500--700\,hPa until 18\,h & marginal ($T$ at 150\,hPa until 12\,h) \\
    \midrule
    AMVs & passes criteria & passes criteria & passes criteria \\
    \midrule
    AMSU-A ch 1--3, 15 (surface-sensing), clear ocean & poorer than reference, large mean departure & marginal (ch 2 in the first 6\,h) & passes criteria \\
    AMSU-A ch 4--6 (lower and middle troposphere), clear ocean & marginal (MetOp-C ch 6 in the first 6\,h); mean departure in MetOp-B ch 4 & passes criteria & passes criteria \\
    AMSU-A ch 7--8 (upper troposphere), clear ocean & poorer than reference (vertical representation) & passes criteria & marginal (MetOp-B ch 8 at 12--24\,h) \\
    AMSU-A ch 9--10 (lower stratosphere) & not usable (above model top) & passes criteria & requires improved upper layers (ch 10 also large mean departure) \\
    AMSU-A ch 11--14 (middle and upper stratosphere) & not usable (above model top) & passes criteria & requires improved top \\
    \midrule
    AHI ch 7--11, 13--16, clear ocean & poorer in water-vapor ch 8--10 in the first 6\,h & passes criteria & passes criteria \\
    \midrule
    MHS ch 3--5, clear-sky operator, all skies & poorer in ch 3--4 until 24\,h & passes criteria & poorer in ch 3--4 in the first 6\,h, and ch 3 at 12--18\,h \\
    \midrule
    All-sky infrared and microwave & not assessable (no condensate) & not assessable (no condensate) & requires cloud fraction in the operator (to be tested) \\
    Land-sensitive channels & not assessed & not assessed & not assessed \\
    \bottomrule
  \end{tabularx}
\end{table}

AIFS-137 passes for most of the
observation types assessed here, including the stratosphere and
clear-sky ocean radiances, with a few layer-level degradations in the first
hours (aircraft temperature at 500--700\,hPa, radiosonde temperature at
850\,hPa and AMSU-A channel 2). AIFS-13 passes for a substantial subset of
tropospheric observations, while showing limitations associated with its
vertical representation, its model top and its initial adjustment. NeuralGCM
similarly passes for many tropospheric observations, with the lowest
aircraft wind departures among the machine-learning models, but shows limitations near the
tropopause and in the stratosphere, an initial adjustment in humidity-sensitive observations, and in
the treatment of all-sky radiances.

The results point to several areas where both the interface and the model configurations
can be improved. All-sky radiance assimilation would require a consistent representation of
clouds on all model levels, including cloud fraction.
Models with a limited vertical extent would also benefit from a higher model top
or an explicit representation of the upper atmosphere when using
observations sensitive to those levels. More frequent forecast states could reduce
errors associated with time interpolation, and a consistent set of surface variables
would allow the use of observations sensitive to the surface.

The purpose of this evaluation is not simply to provide another diagnostic for
comparing machine-learning forecasts: the central question is whether a given model
state can support the assimilation of observations within a common data-assimilation
framework. The screening tests and readiness table provide a practical way to
identify which observations meet these requirements, and when they do not, whether
the limitation comes from the model state, or its temporal or vertical representation.
These results establish the compatibility of a subset of observations
and configurations but do not show that any configuration is ready for
operational cycling: no observations are assimilated in this study, and several
requirements for data assimilation remain untested. Further work is needed,
for observations and regimes identified here as compatible,
to be tested in an actual data assimilation context.
When the identified  model improvements become available, those experiments
can be extended to include more observation types to make full use of the
Earth observing system.

% ============================================================================
\section*{Acknowledgments}
We thank our colleagues at ECMWF for early
access to the latest AIFS checkpoint and for supporting its use. The
computational work for this article was partially performed on resources of
the National Supercomputing Centre, Singapore (\url{https://www.nscc.sg}).
This study was generated using Copernicus Climate Change Service information
2026. Neither the European Commission nor ECMWF is responsible for any use
that may be made of the Copernicus information or data it contains.

%\section*{Funding}

\section*{Conflict of interest}
The authors declare that they have no conflict of interest.

\section*{Author contributions}
C.~Hardy Gas: conceptualization,
methodology, software, investigation, formal analysis, visualization,
writing -- original draft. Y.~Trémolet: conceptualization, methodology,
software, supervision, funding acquisition, writing -- review and editing. F.~Hébert: software,
writing -- review and editing. L.~Adams: software, writing -- review and
editing. F.~Diniz: software, writing -- review and editing. S.~Vahl:
software, writing -- review and editing. T.~Auligné and D. M.~Barker: conceptualization,
funding acquisition, project administration, writing -- review
and editing.

\section*{Data availability}

\emph{Data produced in this study.} The observation-space feedback files
 and the forecasts of each configuration are available from the
corresponding author on request.

\emph{Input data.} All forecasts were initialized from ERA5 \citep{era5}.
AIFS-13 and NeuralGCM used ERA5 hourly data on pressure levels
\citep{era5pl} and on single levels \citep{era5sl}. AIFS-137 and MPAS used
ERA5 single levels \citep{era5sl} and the 137 model levels of the complete
ERA5 archive \citep{era5complete}. All three datasets are available from the
Copernicus Climate Data Store; the model-level fields are served from
ECMWF's MARS archive.
Radiosondes and aircraft observations from NCEP PrepBUFR, together with MetOp-B and
MetOp-C AMSU-A and MHS radiances, were obtained from the NOAA-NASA Joint Archive
(NNJA) of observations for Earth system reanalysis
(\url{https://psl.noaa.gov/data/nnja_obs/}), accessed on 02 September 2026 via
\url{https://registry.opendata.aws/noaa-reanalyses-pds}; no DOI has been
assigned to this archive. Atmospheric motion
vectors were obtained from the University of Wisconsin-Madison Space Science
and Engineering Center (SSEC) via \url{https://tropic.ssec.wisc.edu}.
Himawari-9 AHI radiances and the associated cloud mask (product
AHI-L2-FLDK-Clouds) were obtained from the NOAA Open Data Dissemination
program on Amazon Web Services (\url{https://noaa-himawari9.s3.amazonaws.com}).

\emph{Models and code.} The AIFS-13 weights (AIFS Single v1.0) are
publicly available \citep{aifssingle} and were run with anemoi-inference \citep{anemoi}.
The AIFS-137 checkpoint was provided by ECMWF under early access and is not
publicly available; the model is described by Polichtchouk et al.
\citep{polichtchouk2026,polichtchouk2026ens}. NeuralGCM \citep{NGCM} code
\citep{ngcmcode}, its Dinosaur dynamical core \citep{dinosaur}, and the deterministic 0.7$^\circ$ checkpoint
(\url{gs://neuralgcm/models/}) are publicly available. MPAS v8.2.1
\citep{mpas} is available from Zenodo \citep{mpascode}. The JEDI code used here, including the model interfaces
and VADER recipes, is not yet publicly available.

% ============================================================================

% ============================================================================
\appendix
\section{Full scorecards}
\label{app:scorecards}

\begin{figure}[htbp]
  \centering
  \includegraphics[width=\textwidth,height=1\textheight,keepaspectratio]{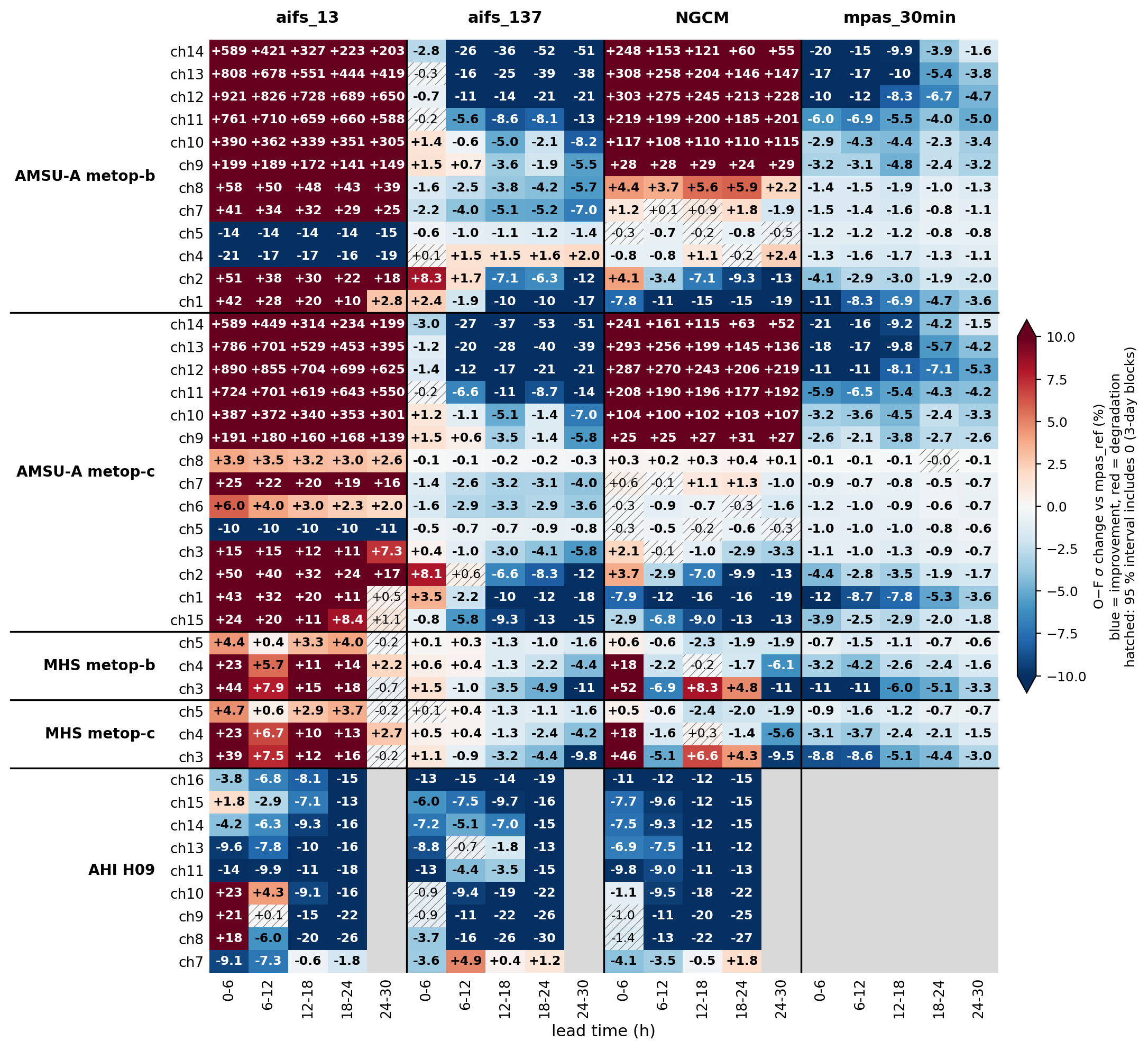}
  \caption{Change in the standard deviation of \ombs{} relative to \mpasref{}
    (\%), by experiment and 6\,h lead window, for the 41 satellite series:
    AMSU-A and AHI over clear skies, MHS channels 3--5 over all skies,
    clear-sky operator.}
  \label{fig:scorecard}
\end{figure}

\begin{figure}[htbp]
  \centering
  \includegraphics[width=\textwidth,height=0.94\textheight,keepaspectratio]{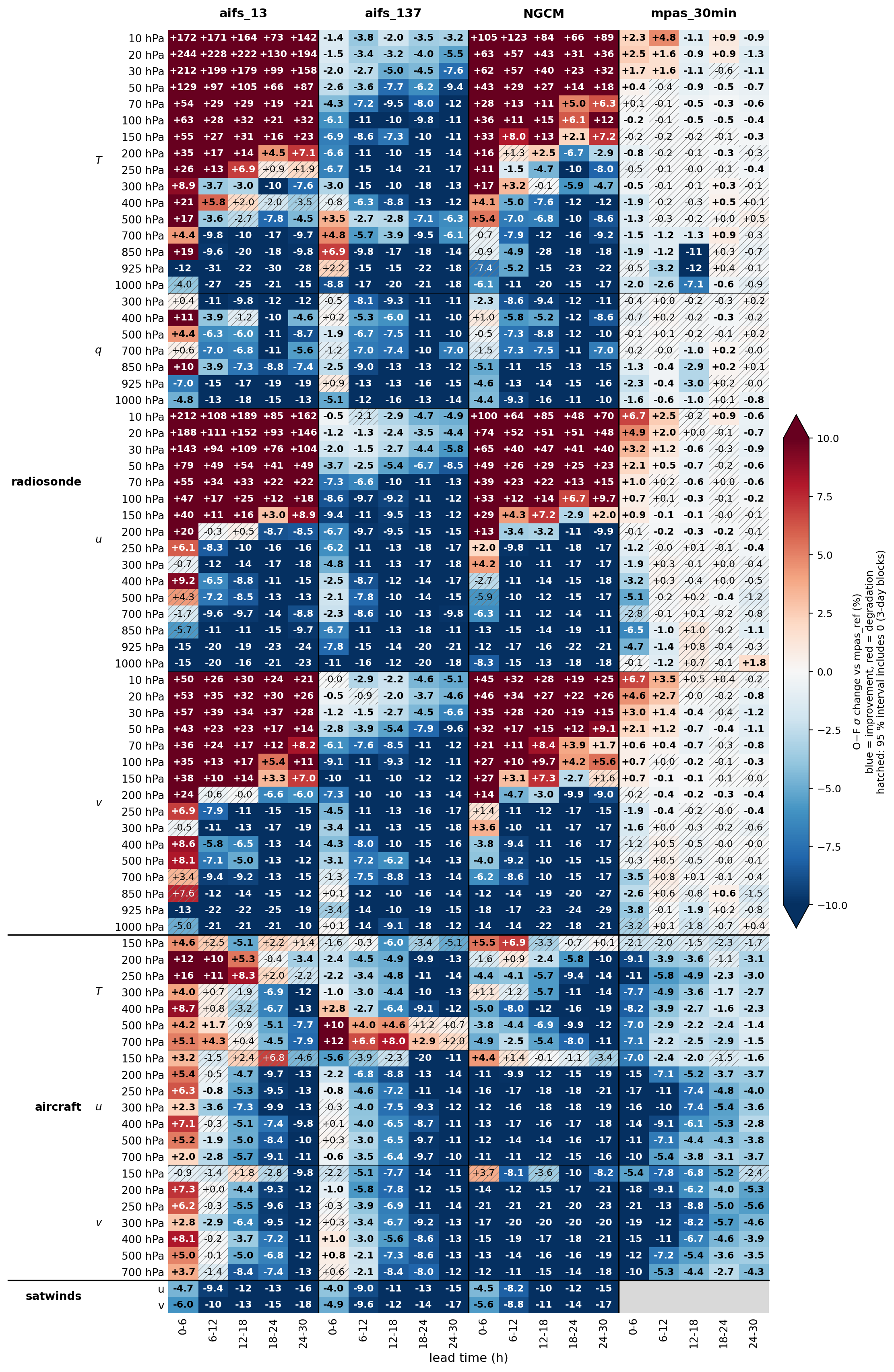}
  \caption{As Fig.~\ref{fig:scorecard}, for the conventional observations:
    radiosonde and aircraft by pressure layer, and the AMVs.}
  \label{fig:pressure}
\end{figure}

Figs.~\ref{fig:scorecard} and~\ref{fig:pressure} give $\Delta\sigma$ for every series,
experiment and 6\,h lead window, with the significance of each change from the
paired block bootstrap of Section~\ref{sec:metrics}. In the conventional
scorecard, radiosonde and aircraft rows are pressure layers, with the surface
at the bottom of each variable's block; each layer is labeled by its
higher-pressure edge and extends up to the label of the row above (e.g.
1000\,hPa: 925--1000\,hPa). AHI has no 24--30\,h window. The scorecards are
the basis of the compatibility classification (Table~\ref{tab:readiness}).

\end{document}